\documentclass[11pt]{amsart}

\usepackage{amsmath,amssymb,latexsym,amsthm,enumerate}
\usepackage{verbatim}
\usepackage{comment}
\usepackage{hyperref}

\usepackage{graphicx}
\usepackage{subcaption}
\usepackage{xcolor}

\newtheorem{theorem}{Theorem}[section]

\newtheorem{lemma}{Lemma}[section]
\newtheorem{remark}{Remark}[section]

\def\BEN{\begin{enumerate}}  \def\BI{\begin{itemize}}
\def\EEN{\end{enumerate}}   \def\EI{\end{itemize}}

\def\beq{\begin{eqnarray}} \def\eeq{\end{eqnarray}}

\def\al*#1{\begin{align*}#1\end{align*}}

\def\ga*#1{\begin{gather*}#1\end{gather*}}

\def\alat*#1#2{\begin{alignat*}{#1}#2\end{alignat*}}
\def\bea{\begin{eqnarray*}}
\def\eea{\end{eqnarray*}}
\def\ml*#1{\begin{multline*}#1\end{multline*}}

\def\mbb{\mathbb} \def\mbf{\mathbf} 
\def\mc{\mathcal} \def\unl{\underline} \def\ovl{\overline}

\def\P{{\mathbb P}} \def\le{\left} \def\ri{\right} 

\def\E{{\mathbb E}}   \def\R{{\mathbb R}}
\def\N{{\mathbb N}}

\def\te#1{\mathrm{e}^{#1}}   
\def\WT{\widetilde}
\def\WH{\widehat}

  \def\im{\item} 
\def\I{\mbf I}     \def\a{\alpha} \def\b{\beta}

\def\e{\epsilon}    
     
\def\t{\tau}     
  \def\q{\qquad} 
\def\F{\Phi}    
  \def\td{\text{\rm d}}
\numberwithin{equation}{section}

\newcommand{\halmos}{{\mbox{\, \vspace{3mm}}} \hfill\mbox{}}

\newcommand{\BRA}[1]{{{\left\{#1\right\}}}} 
\newcommand{\PAR}[1]{{{\left(#1\right)}}} 
\newcommand{\SBRA}[1]{{{\left[#1\right]}}} 
\renewcommand{\leq}{\leqslant}
\renewcommand{\geq}{\geqslant}

\makeatletter
\newcommand{\labitem}[2]{%
\def\@itemlabel{\textbf{#1}}
\item
\def\@currentlabel{#1}\label{#2}}
\makeatother

\begin{document}

\title[Optimally selling a defaultable security with gap and volatility risks]{Optimal time to sell a stock in the presence of
gap, default and volatility risks}
\thanks{{\it Acknowledgements:}  
AM was supported in part by  EPSRC grants EP/V009478/1 and EP/W006227/1. DM was supported in part by CRM-ISM Postdoctoral Fellowship and by a FRQNT Postdoctoral Fellowship (369449) from the Fonds de Recherche du Qu\'ebec.
AM and DM would like to thank the Isaac Newton Institute for Mathematical Sciences, Cambridge, for support and hospitality during the programme \textit{Stochastic systems for anomalous diffusion} where work on this paper was undertaken. This work was supported by EPSRC grant no EP/R014604/1.}

\author{Aleksandar Mijatovi\'{c}}
\address{Department of Statistics, University of Warwick, UK}
\email{a.mijatovic@warwick.ac.uk}

\author{Martijn R. Pistorius}

\author{Dante Mata}
\address{D\'epartement de math\'ematiques, Universit\'e du Qu\'ebec \`a Montr\'eal, Montr\'eal, QC}
\email{mata\_lopez.dante@uqam.ca}

\keywords{Optimal prediction, prophet's drawdown, optimal stopping, drawdown,
reflected process, spectrally negative L\'evy process}

\subjclass[2000]{60G51, 60G17}
\date{\today}

\begin{abstract}
Consider a small investor who holds a stock that is subject to default risk 
and seeks to identify the optimal time to sell the asset
in the sense of minimizing the ``prophet's drawdown'', 
which is the ratio of the ultimate maximum of the stock price at the time default and the
value of the stock price at the moment of sale.
Assuming that default occurs at
a constant rate and that at the moment of default there is a random 
recovery value, we solve this
stochastic optimisation problem explicitly in the case the log-price of the stock prior to default is modelled by a general spectrally negative L\'{e}vy process. We provide an algorithm for the computation of the optimal exercise policy in terms of the L\'evy measure, volatility and drift parameters of the L\'evy process and apply this algorithm to a number of widely used models  in the literature.
\end{abstract}

\maketitle

\section{Introduction}\label{sec:intro}
It is a classical problem to identify trading 
rules for buying and selling stocks that optimally balance 
the potential for making a gain and the possibility of sustaining a loss.
In various settings~\cite{BGP,GPS,PdT,SXZ,zervos,Zhang} optimal investment problems of this type  have been investigated under a number of different criteria. One common optimisation objective  to gauge the profitability of 
a selling rule is the {\it prophet's drawdown}, defined as the ratio of the maximum value up to a (possibly random) time horizon and the value of the stock at the moment of sale. In this paper we consider an investor who holds a stock and seeks to find an optimal strategy in this sense. Restricting ourselves to the case of a small investor, we assume that the impact of her trading on  the market price is negligible. 
In such a setting we are in particular concerned with the influence of two particular sources of risk
on the form of the optimal investment rule:
(a) sudden unexpected downward movements 
in the price (``gap risk'') and (b) forced  liquidation of the stock at some future random epoch $T$ at which only a random percentage $\rho$ of the stock value is recovered (``default risk''). Such a forced liquidation could for example occur in the case of a default of the company, counterparty, or intermediary. We consider this optimization problem in a stylized stock price model that incorporates both features.  We take the stock price process prior to the moment of default to evolve according to a spectrally negative exponential L\'{e}vy process. Exponential L\'{e}vy models capture the gap risk, and have been advocated  on the basis of their analytical tractability and empirical support  that a number of data studies have provided for these models (see {\em e.g.}~\cite{levboybook2},~\cite{ContTankov}). In the case of exponential L\'{e}vy models without positive jumps~\cite{CarrWu} and~\cite{MS} have presented case studies of specific parametric equity and credit risk models of this type. To model the time of default we adopt an elementary reduced form approach. We suppose that a jump-to-default of the stock price of $(1-\rho)\times 100\%$ occurs after an exponential time and take the time of default $T$ and $\rho$ to be independent of each other and of the stock-price up to time $T$.  The analysis of the problem under more elaborate and realistic stock-price and default-time models is left for future work.

The spectrally negative L\'evy model allows us to derive concise, semi-explicit and numerically tractable expressions for the solution of the optimisation problems. Notably, the optimal selling strategy can be broken down into three possible scenarios:\\
(a) sell immediately;\\
(b) hold the stock until default;\\
(c) wait until the ratio between the stock value and its historical maximum falls above/below a certain threshold.

These scenarios are completely characterised in terms of the drift, the diffusion, and the jump measure of the underlying L\'evy process (see Table \ref{TABLE}). In addition, the value function can be computed in terms of the associated Laplace exponent, as well as the so-called \textit{scale function} for spectrally negative L\'evy processes. It is noteworthy that our assumptions on the underlying process are  general and include cases in which the scale function is not explicitly or semi-explicitly available. This could be, for instance, the case when the jump measure is estimated empirically from time series data as in \cite{GS2010, Caruana}. However, the simple and numerically stable algorithm in~\cite{MVJ} for the evaluation of scale functions is directly applicable for solving numerically the optimisation problem  in general, including in scenario~(c) where the optimal exercise level is required (see Section~\ref{sec:ex} below for the description of the algorithm and its application to models of interest in the literature).

In terms of the prophet's drawdown, we consider two associated optimisation problems: the minimization of the prophet's drawdown and the  maximization of the reciprocal of the prophet's drawdown. It turns out that both of these problems may be phrased as optimal stopping problems for the drawdown process. In the setting described above we derive complete solutions to these optimal stopping problems. In particular, we derive an analytically explicit description of the impact of ``default risk'' and ``gap risk'' on the form of the optimal strategy. Moreover, we provide a fast and stable numerical algorithm, based on~\cite{MVJ}, for solving both optimal stopping problems 

Our results are explained in a short \href{https://youtu.be/SPCRrN8Xawo}{YouTube presentation}~\cite{YouTube_talk} on the \href{https://www.youtube.com/@prob-am7844}{Prob-AM channel}.

\subsection{Related literature and the novelty of our results}
Optimal trading strategies, similar to the ones in (a)-(c) above, have been investigated in various settings.  
The problem of optimally selling a stock in a geometric Brownian motion setting on a finite horizon was phrased and explicitly solved in~\cite{SXZ} and~\cite{PdT}. The related problem of adaptively stopping a stochastic process as close as possible to its ultimate supremum on a finite horizon was solved for the case of Brownian motion by~\cite{GPS} and for the case of  spectrally positive stable processes by~\cite{BGP}. The case of a mean reverting diffusion until its first hitting time of zero was considered by~\cite{ET}. The novelty of our approach in this context is in that on one hand we allow a general structure of the jumps of the spectrally negative L\'evy process while on the other we obtain algorithmically tractable optimal policies for  the stochastic optimisation problem. This innovation is relevant as it makes our approach robust to the specification of jumps in the model, allowing for instance the model dynamics to be estimated from stock returns. 

\cite{Zhang} and~\cite{zervos} 
considered the problem of finding the optimal strategy if repeated selling and buying back of a single unit is permitted in a Brownian setting and a general diffusion setting, respectively. In continuous models an alternative and related 
criterion is the difference of the trading time away from the actual time that a stochastic process attains its maximum over the specific horizon: in the case of a finite horizon, this problem was solved under the drifted Brownian motion model by~\cite{PdT7}. \cite{BvS} considered this prediction problem for general L\'{e}vy processes on an infinite horizon. 
In the presence of jumps, our approach, which minimises the distance from the ultimate supremum of the stock price (rather than minimising the distance between the exercise time and the time at which the ultimate supremum is attained) is 
 arguably more relevant in practice: allowing for gap risk, the stock price might have a large negative jump during any short time interval.
\cite{AK} have also considered this prediction problem for exponential L\'evy processes, however their approach is focused on stable L\'evy processes where standard time change techniques allow them to transform the problem into one driven by a Brownian motion. We remark that our approach is entirely different from the one in~\cite{AK}, covering a wide non-parametric class of spectrally negative L\'evy processes.

Optimal stopping problems driven by Markov processes and their running maximum or minimum are an active area of research. Often in such models drawdowns away from the supremum arise in stopping criteria. \cite{GR} consider the pricing of American options in a diffusive model, where the drift and volatility parameters depend on both the running maximum and the drawdown process. Similar optimal stopping problems involving drawdowns in a diffusive setup have been studied in \cite{GKL, GL}. In particular, \cite{GL} consider two stopping problems driven by a geometric Brownian motion, where the dynamics might be terminated upon the last time that the underlying process reaches its running maximum, or running minimum. Regarding stopping problems driven by jump processes, \cite{RZ} study a utility maximisation problem driven by a L\'evy process, where the discount factor is penalised by the occupation time of drawdowns that exceed a given tolerance level, thus reflecting an investor's anxiety towards large drawdowns. \cite{CvS} work on the problem of predicting the last time a L\'evy process attains its supremum. By performing a proper Markovian transform,  \cite{CvS} express their problem as an optimal stopping problem driven by the  reflected L\'evy process at the supremum. This classical transformation approach also constitutes the first step in our analysis, allowing us to express our original optimisation problems as optimal stopping problems driven by a reflected L\'evy process, see Section~\ref{sec:MP} below for details.

\subsection{Organisation of the paper} The remainder of the paper is organized 
as follows. Section~\ref{sec:main} describes the optimisation problems~\eqref{vsm} and~\eqref{vsm2}, states the main results, Theorems \ref{cor7} and \ref{cor6}, and discusses how the gap, default and volatility risks 
determine the optimal strategies (via the L\'evy measure, Gaussian component and the drift parameter of the model).
Section~\ref{sec:ex} presents an algorithm for numerically computing optimal strategies  in terms of the characteristics of the L\'evy process and applies it to a number of models used in the literature.   Via a Markovian 
projection,  Section~\ref{sec:MP} expresses Problems~\eqref{vsm} and~\eqref{vsm2}  as  Markovian optimal stopping problems for the reflected L\'evy process.
In Section~\ref{sec:HJB}, the associated HJB equations and verification results are given. 
Sections~\ref{sec:sol} and~\ref{sec:supop} are devoted to solving the two optimal stopping problems.

\section{Main results}\label{sec:main}
\subsection{Problem formulation}
Let  the random elements $X,T,\rho$ on a complete probability space $(\Omega,\mc A, \P)$ be as follows:  $X=(X_t, t\ge 0)$ is a real-valued stochastic process 
with c\`{a}dl\`{a}g paths started from a constant $X_0$, $T$ a strictly positive finite random variable and $\rho$ a random variable taking values in $[0,1]$.
A model for the stock price 
$S=(S_t, t\ge 0)$ 
and its supremum process 
$S^*=(S^*_t, t\ge 0)$
can be defined in terms of these ingredients:
\begin{equation}
\label{eq:Model}
S_t := \begin{cases} \exp\left(X_t\right), & t\in[0, T);\\
\rho\,\exp\left(X_{T-}\right) , & t\in[ T,\infty);
\end{cases},
\end{equation}
and $S^*_t:= \sup_{u\in [0, t]} S_u \vee M_0$. Note that
$X_{T-}:=\lim_{t\uparrow T}X_t$ exists since $X$ is c\`{a}dl\`{a}g and the constant $M_0= S^*_0\ge S_0=\te{X_0}>0$ represents the value of $S^*$ at time $0$. Note that $S^*_0$ may be strictly larger than $S_0$, for example, due to the observations of the stock price prior to time $0$. Throughout this paper we use the notation $g\vee h := \max\{g,h\}$, $g\wedge h := \min\{g,h\}$ for $g,h\in\mbb R$. In the definition  of the stock price in~\eqref{eq:Model}, the process $X$ models the \textit{log-spot} up to the \textit{default time} $T$, at which the stock price drops to the \textit{recovery rate} of $\rho\times100\%$ of its value just before $T$ and can be bought or sold at this recovery level at the default time $T$.

Let  
$\mbf F = (\mc F_t, t\ge 0)$ \label{page:filtration_X}
denote throughout the paper
the $\P$-completed, right-continuous filtration generated by 
the processes $X$. Throughout this paper we note the indicator of a set $A$ by $\mathbf I_A$. Two natural criteria arise in the formulation of the problem of optimally selling the stock $S$ as close as possible to its all-time maximum, leading to the following two distinct stochastic optimisation problems:   find $\mbf F$-stopping times $\tau^*,\tau_*$ in   $\mc T_{\mbf F}$, satisfying:
\begin{align}
V^{\mathrm I}_{\tau^*} &= \inf_{\tau\in\mc T_{\mbf F}} V^{\mathrm I}_{\tau},\quad V^{\mathrm I}_{\tau}:=\E\le[\frac{S^*_{T}}{S_\tau}
\I_{\{\tau < T\}} + \frac{S^*_{T}}{S_{T}}\I_{\{\tau\ge T\}}
\ri],\label{vsm}\tag{INF}\\
V^{\mathrm S}_{\tau_*} &= \sup_{\tau\in\mc T_{\mbf F}} V^{\mathrm S}_{\tau},\quad V^{\mathrm S}_{\tau}:=\E\le[\frac{S_\tau}{S^*_{T}} \I_{\{\tau < T\}} + \frac{S_{T}}{S^*_{T}}\I_{\{\tau\ge T\}}
\ri].\tag{SUP}\label{vsm2}
\end{align}
\begin{remark}
\begin{enumerate}[(a)]
\item Minimisation and maximisation over all $\mbf F$-stopping times in $\mc T_{\mbf F}$
in~\eqref{vsm} and~\eqref{vsm2}, respectively, is natural
from the point of view of a small investor, as they can only observe 
the fluctuations of the stock price
$S$ before its default and statistically estimate the law of its log-spot $X$.
The time $T$ of the default of $S$
and the recovery rate
$\rho$ 
are  one-off events whose laws cannot be estimated by  the small investor. (Note that if $\tau=\infty$, since $T<\infty$, $S_\tau$ is well-defined by~\eqref{eq:Model}.)
\item No assumption on the joint law of the random elements 
$X,T,\rho$
is needed for the formulation of 
Problems~\eqref{vsm} and~\eqref{vsm2}.
However, note that the 
non-Markovianity of
$S$ is an intrinsic feature of the model:
even if 
$X$ is  strong Markov, 
$S$ 
will still be non-Markov 
if e.g. $T$ is not constant, as knowing the price $S_t$
at time $t\in\R_+:=[0,\infty)$
says nothing about whether the default has occurred 
before $t$. 
\label{rem:nonMarkov}
\item  Problems~\eqref{vsm} and~\eqref{vsm2}
are not standard in the sense of optimal stopping theory as 
the random variables under the expectations depend on the evolution 
of $S$ after choosing to stop at  $\tau$.
\item The right-hand side  in Problem~\eqref{vsm2} is nonnegative and smaller or equal to one.
However, to ensure $\inf_{\tau\in\mc T_{\mbf F} }V^{\mathrm I}_{\tau}<\infty$ in Problem~\eqref{vsm},
throughout the paper we impose 
that  the recovery rate  $\rho$ after default is not zero, $\P(0<\rho\leq 1)=1$,
and that the following condition holds: 
\begin{equation}\label{eq:intS}
\E[S^*_{T}]  < \infty  \quad \& \quad \> \exists \epsilon>0\>\text{ s.t. }\>\E\left[S_T^{-(1+\epsilon)}\right]<\infty.
\end{equation}
\end{enumerate}
\end{remark}
\subsection{The optimal selling strategies}
The literature on minimising prophet's drawdown~\cite{SXZ, PdT}
in the setting of Brownian motion suggests that the solution for 
type of problem as in~\eqref{vsm} and~\eqref{vsm2} 
should be expressed in terms of levels of the ``drift'' 
of the stock $S$ below (resp. above) which one should sell immediately
(resp. hold until $T$). One of the aims of our analysis is to understand
how these levels depend on the default, gap (i.e. down-jump) and volatility
risks. We specify a non-Markovian model (cf. Remark~\eqref{rem:nonMarkov}
above) for the stock price $S$ by making the following further assumptions, which exhibit 
these risk characteristics while allowing a complete solution of Problems~\eqref{vsm} and~\eqref{vsm2}:
\begin{enumerate}
\labitem{(A1)}{As1}  The random elements $X,T,\rho$ are mutually independent. 
\labitem{(A2)}{As2}  
The process $X$ has stationary, independent increments, non-monotone paths and no positive jumps.
\labitem{(A3)}{As3}  
The default time $T$ is exponentially distributed with 
mean
$q^{-1}\in(0,\infty)$.
\labitem{(A4)}{As4}
The random recovery rate $\rho$ satisfies 
$\unl R:=\E[\rho]\in(0,1]$
in~\eqref{vsm2} and 
$\ovl R:=1/\E[\rho^{-1}]\in(0,1]$ in~\eqref{vsm}.
\end{enumerate}

The process 
$X$ 
in~\ref{As2} 
is known as a spectrally negative L\'{e}vy process, 
i.e. a L\'evy process without positive jumps
(see monographs~\cite{bert96} and~\cite{Sato} for background on L\'{e}vy processes). 
Assumption~\ref{As1} reflects the fact that we are considering
a small investor who can only observe the stock price evolution and cannot anticipate neither the default time 
$T$
nor the recovery rate 
$\rho$ 
in the case of default. 
Assumption~\ref{As3} implies that the default rate of 
$S$
is constant and equal to 
$q$,
while~\ref{As4} 
makes no distributional assumptions on 
$\rho$ other than 
the integrability  of
$1/\rho$ in~\eqref{vsm}
and non-triviality $\P[\rho>0]>0$ 
in~\eqref{vsm2}. 
The solutions of Problems~\eqref{vsm2} and~\eqref{vsm}
are as follows.

\begin{theorem}\label{cor7}
Let Assumptions~\ref{As1}-\ref{As4} hold, and assume that the jump measure of $X$ admits a completely monotone density.
Then Problem~\eqref{vsm2} admits the following solution.
\begin{itemize}
\item[(i)] If $\E[S_{T}] \leq S_0$  then it is optimal to {\bf sell immediately}.

\item[(ii)] If $\E[S_{T}] > S_0$ and  $\E\le[\frac{S_{T}}{S^*_{T}}\ri]< \E\le[\frac{S_0}{S^*_{T}}\ri]$
then, for a unique level $b_*\in(0,\infty)$, it is optimal  to {\bf sell at the first moment  $S_t$ is greater 
than $\exp(-b_*)\, S^*_t$} (if that occurs before the time of default $T$).

\item[(iii)] If $\E[S_{T}] > S_0$ and $\E\le[\frac{S_{T}}{S^*_{T}}\ri]\ge\E\le[\frac{S_0}{S^*_{T}}\ri]$,
it is optimal to {\bf wait until the moment of default} $T$.
\end{itemize}
\end{theorem}
\begin{theorem}\label{cor6} 
Let~\ref{As1}--\ref{As4} and~\eqref{eq:intS} hold. Assume $S^*_0=S_0$ and define the quantity
\begin{equation*}\label{eq:Jt}
J_{\mathrm I} := \liminf_{\e\searrow 0} \frac{1}{\e} \le[ \E\le[\frac{S^*_{T}}{S_{T\wedge\e}}\ri]  - \E\le[\frac{S^*_{T}}{S_0}\ri]\ri],
\end{equation*}
where $g\wedge h := \min\{g,h\}$ for $g,h\in\mbb R$.
Then Problem~\eqref{vsm} admits the following solution.
\begin{itemize}
\item[(i)] If $J_{\mathrm I}\ge 0$ then it is optimal to {\bf sell
immediately}.
\item[(ii)] If $\E\le[\frac{1}{S_{T}}\ri] > \frac{1}{S_0}$ 
and $J_{\mathrm I}<0$, then for some level $a^*\in(0,\infty)$,
it is optimal to {\bf sell at the
first moment $S_t$ is smaller than} $\exp(-a^*)\,
S^*_t$ (if that occurs before the time of default $T$).
\item[(iii)] If $\E\le[\frac{1}{S_{T}}\ri] \leq \frac{1}{S_0}$, 
then it is optimal to {\bf wait
until the moment of default} $T$.
\end{itemize}
\end{theorem}

\begin{remark}\label{rem:main:thm}
\begin{enumerate}[(I)]
\item Theorems~\ref{cor7} and~\ref{cor6} show that Problems~\eqref{vsm2} and~\eqref{vsm}
have different but structurally symmetric solutions: sell immediately 
if the correct notion of ``drift'' of the stock price (expected value at default $\E[S_{T}]$ in~\eqref{vsm2}
and the right derivative of the cost of waiting a small deterministic time $-J_{\mathrm I}$ in~\eqref{vsm}) is below a certain level, keep until default if 
it is above a certain level and, in the intermediate cases, wait until the drawdown 
process $S^*/S$ crosses the levels 
$\exp(b_*)$
from above in~\eqref{vsm2}
and 
$\exp(a^*)$
from below in~\eqref{vsm}. This effect of the ``drift'' will be explained in terms of the model parameters in Section \ref{Sec:Drift:Level} below.
\item To model the impact of impatience, 
we pose a generalised version of Problem~\eqref{vsm2} in Section~\ref{sec:general:sup} were we include an exponential impatience factor. The solution of this generalised problem is given in Section~\ref{sec:supop}.
While the analogous generalisation of Problem~\eqref{vsm}
is feasible, it does not make economic sense and is hence not considered. 
\item Theorem~\ref{thmI} (resp.~\ref{thm:22}), stated and proved in Section~\ref{sec:sol} (resp.~\ref{sec:supop}) below, 
implies Theorem~\ref{cor6} (resp.~\ref{cor7})
and gives explicit analytical characterization 
of the level $a^*$ (resp. $b_*$),
see equation~\eqref{eq:astar}  (resp.~\eqref{eq:b_star}).
The level $b_*$ in~\eqref{eq:b_star} is given \textit{explicitly} in terms of the Laplace exponent of the L\'evy process $X$ and its inverse. 
The characterisations in~\eqref{eq:astar}  of the level $a^*$ lends itself to a direct application of the algorithm in~\cite{MVJ} (for efficient evaluation of scale functions of spectrally negative L\'evy processes). This yields a fast and stable numerical procedure for computing $a^*$; see Section~\ref{sec:ex} below for optimal strategies in a number of models arising in the literature.
\item Under~\ref{As2} and~\ref{As3}, the conditions in~\eqref{eq:intS}
(in Theorem~\ref{cor6})
take an explicit form in terms of the default rate 
$q$
and the characteristics exponent of $X$, see e.g.~\eqref{eq:cond} below. In the case $S_0^*=S_0$, condition $J_I\geq 0$ in Theorem~\ref{cor6} is (by Lemma~\ref{lem:g} below) equivalent to $A^*\geq B^*$
in Theorem~\ref{thmI}. Moreover, Theorem~\ref{thmI} implies a generalisation of Theorem~\ref{cor6} to $S^*_0\geq S_0$ (with $J_I$ as above with $S_0^*=S_0$ and the strategy in Theorem~\ref{cor6}(ii) resulting in  immediate selling if $\exp(-a^*)S^*_0\geq S_0$). 
\item The structure of the solutions in Theorems~\ref{cor7} and~\ref{cor6} 
does not explicitly depend on spectral negativity of $X$,
suggesting a natural conjecture that these results would also hold for 
a general L\'evy process $X$ (under appropriate integrability conditions).
\end{enumerate}
\end{remark}
\subsection{Structure of the threshold drift levels in Problems~\eqref{vsm2} and~\eqref{vsm}}\label{Sec:Drift:Level}
We denote the default time $T$ satisfying Assumption~\ref{As3} by $T_q$ and, as in~\ref{As4}, write
$\unl R = \E[\rho]\in(0,1]$ (resp. $\ovl R = 1/\E[\rho^{-1}]\in(0,1]$) in Problem~\eqref{vsm2} (resp.~\eqref{vsm}).
In order to translate the conditions in Theorems~\ref{cor7} and \ref{cor6} into
explicit conditions on the L\'{e}vy triplet of the  process $X$~\cite[Def.~8.2]{Sato}, we fix some further notation. 
Under the integrability condition  $\E[\max\{-X_1,0\}]<\infty$,\footnote{Equivalent by~\cite[Thm~25.3]{Sato} to $\int_{(-\infty,-1)}|x|\nu(\td x)<\infty$.} 
the L\'{e}vy process $X$ admits the following decomposition for any $t\ge0$:
$$X_t = X_0 + \mu t + Z_t, \quad Z_t := \kappa t + \sigma W_t + L_t, \quad
 L_t := \int_{[0,t]\times\mbb (-\infty,0)} x (\pi(\td s\otimes \td x)-\td s\otimes\nu(\td x)),$$
where 
$\sigma^2\in[0,\infty)$ is the Gaussian coefficient of $X$, $W$ is a standard Brownian motion independent of  
  the Poisson random measure 
$\pi(\td t \otimes \td x)$
with compensator  equal to the product measure $\td t\otimes\nu(\td x)$ 
of the Lebesgue measure $\td t$ and the L\'{e}vy measure $\nu$ of $X$ on $(\R_+ \times\mbb R\backslash\{0\},\mc B(\R_+ \times\mbb R\backslash\{0\}))$. 
The L\'evy measure $\nu$  on $(\mbb R\backslash\{0\},\mc B(\mbb R\backslash\{0\}))$
satisfies the integrability condition 
$\int_{\mbb R\backslash\{0\}}(x^2\wedge 1)\nu(\td x)<\infty$
and, since $X$ has no positive jumps, is supported in $(-\infty,0)$.
The constant $\mu$ is the yield or drift satisfying $\E[\te{X_t-X_0}]=\exp(\mu
t)$, and hence $\mu=\psi(1)$  where the Laplace exponent $\psi(\theta) := \log \E[\te{\theta
(X_1-X_0)}]$ of $X$ is 
defined for all $\theta \in \Theta$ in its domain  $\Theta= \{\theta\in\mbb R: \E[\te{\theta
X_1}]<\infty\}$. (Note that $\Theta$ necessarily 
 includes $\mbb R_+$ as $X$ has no positive jumps.)
By the L\'{e}vy-Khintchine formula (see~\cite[Eq. (8.5)]{Sato} with $z=-\mathrm{i}\theta$ and cut-off function $\I_{ (-1,1)}$),  
 we obtain an explicit representation for the Laplace exponent $\psi$  of $X$,
\begin{equation}
\label{PSI}
\psi(\theta) = \frac{\sigma^2}{2}\theta^2 + (\mu+\kappa)\theta + J(\theta),
\end{equation}
where $J(\theta) := \int_{(-\infty,0)}[\te{\theta x} -1-\theta x \I_{\BRA{x \in (-1,0)}}]\nu(\td x)$, and  the parameter  $\kappa:=-\frac{\sigma^2}{2} - J(1)$, which makes
 the process $\exp(Z)=(\exp(Z_t),t\geq0)$ into a martingale. 
 It follows directly from the definition and H\"older's inequality that the function 
$\psi$ is strictly convex in the interior of its domain $\Theta$,  $\psi(0)=0$ and  $\psi(\theta)\to\infty$
when $\theta\uparrow\infty$.\footnote{Since $X$ has non-monotone paths by Assumption~\ref{As3}, we have $\P(X_1-X_0>0)>0$, implying the limit.} Denote the right inverse of the Laplace exponent $\psi$ of $X$ in~\eqref{PSI} by 
\begin{equation}
    \label{eq:Inverse_of_psi} \Phi(s):= \sup\{\theta\in\Theta:
\psi(\theta)=s\}, \qquad s\ge
0.
\end{equation}
\begin{table}[t]
\centering
\begin{tabular}{r|cc}
Optimal strategy & Supremum problem \eqref{vsm2} & Infimum problem \eqref{vsm}\\ 
\vspace{-0.4cm}\\
\hline
\vspace{-0.4cm}\\
Sell immediately & $\mu \leq m_*:= q(1 - \unl R) $ & $\mu \leq  m_{**}:= J(1)  
+ \frac{J(\Phi(q)-1) - J(\Phi(q)) +J(-1)(\Phi(q)-1)}{\Phi(q)}$\\ 
&& $\q\ +\  q(1/\ovl R -1)\,(1 - 1/\Phi(q))$\\
\vspace{-0.4cm} \\
Hold until default & $\mu \ge M_*:=\frac{\sigma^2}{2} + \frac{J(\Phi(q)) - J(1)\Phi(q)}{\Phi(q)(\Phi(q)-1)}$  & 
$\mu\ge M_{**}:=\sigma^2  + J(1) + J(-1) $\\
& $\ \q\ +\ m_*(1 + 1/\Phi(q)) $ & $+q(1/\ovl R -1)$ \\
\vspace{-0.4cm}
\\
\end{tabular}
\medskip
\caption{{\small Displayed are the ranges of the drift parameter $\mu$ under which the strategies of ``immediate selling'' and ``holding until the epoch of default'' are optimal in the optimisation problems \eqref{vsm} and \eqref{vsm2}. The ranges are given in terms of the constants $\unl R=\E[\rho]$, $\ovl R=1/\E[\rho^{-1}]$, the volatility $\sigma$, the default rate $q>0$, the Laplace exponent $\psi$, the right inverse $\Phi$ of $\psi$, and the function  $J(\theta)=\int_{(-\infty,0)}
[\te{\theta x}-1-\theta x\I_{\BRA{x \in (-1,0)}}]\nu(\td x)$ for $\theta\in\Theta$, where $\nu$ is the L\'{e}vy measure of $X$. The derivation of the formulae for  $m_{**}, M_{**}$ and $m_*,M_*$, based on  Theorems~\ref{thmI} and~\ref{thm:22}, are in Appendices~\ref{app:Inf} and~\ref{app:Sup} below, respectively.}\label{TABLE} }
\end{table}
As  claimed in Remark \ref{rem:main:thm}(I), the correct notion of the drift of the L\'evy process will determine the optimal strategy in our stochastic optimisation problems. We devote the remainder of this section to a preliminary analysis that will shed light on this claim. Straightforward manipulations, using the formula in~\eqref{PSI} and the fact $\psi(\Phi(q))=q$,
yield the results reported in Table~\ref{TABLE}. Thus, in either of the two problems
it is optimal to sell immediately or keep the stock until the moment of default depending on whether 
the yield $\mu$ of $S$ is lower or higher than certain threshold values. In the case that the yield takes a value in between 
the two thresholds, by Theorems~\ref{thmI} and~\ref{thm:22} below, the optimal strategies are to sell the stock at the first time  the ratio 
$S_t/S^*_t$ drops below  (Problem \eqref{vsm}) or rises above  (Problem \eqref{vsm2}) a certain level.

In Problem~\eqref{vsm}, the lower and upper threshold levels $m_{**}$ and $M_{**}$ admit the additive decompositions
$$ 
m_{**} = \mu_-^{\text{Vol risk}} + \mu_-^{\text{Jump risk}} + \mu_-^{\text{Default risk}},
\q
M_{**}  = \mu_+^{\text{Vol risk}} + \mu_+^{\text{Jump risk}} + \mu_+^{\text{Default risk}},$$
where $\mu_\pm^{\text{Vol risk}}$, $\mu_\pm^{\text{Jump risk}}$ and $\mu_\pm^{\text{Default risk}}$ 
are the threshold levels that apply if the only risk is the (i) ``volatility risk'' ({\em i.e.}, there are no jumps 
$(\nu\equiv 0)$ and there is full recovery at default $(\ovl R=1)$); (ii) ``jump risk'' ({\em i.e.}, $\sigma=0$, 
$\ovl R=1$) and (iii) ``default risk'' ({\em i.e.}, $\sigma=0, \nu\equiv0$). 
More specifically, in Problem \eqref{vsm} we have 
$$
M_{**}: \qquad \mu^{\text{Vol risk}}_+=\sigma^2,\quad\mu_+^{\text{Default risk}} = q(1/\ovl R-1),\quad
\mu_+^{\text{Jump risk}} = J(1) + J(-1),
$$
$$
m_{**}: \qquad \mu_-^{\text{Vol risk}}=0,\quad \mu_-^{\text{Default risk}} = \mu_+^{\text{Default risk}}\,(1-1/\Phi(q))\quad \text{and}
$$
$$
 \mu_-^{\text{Jump risk}} = \mu_+^{\text{Jump risk}} - \frac{J(-1)}{\Phi(q)} - \frac{J(\Phi(q)) - J(\Phi(q)-1)}{\Phi(q)}.
$$

Thus, in the infimum problem with full recovery ($\ovl R=1$) 
and without jumps ($\nu\equiv 0$), we find that it is optimal to sell the stock immediately 
or to keep it until the time of default according to whether we have a non-positive log-return ($\mu\leq \mu_-^{\text{Vol risk}}  =  0$)
or a log-return larger than the variance  of the log-price per unit time $(\mu\ge \mu_+^{\text{Vol risk}} = \sigma^2)$. 
These observations are 
in agreement with the optimal strategy in the case of the default-free finite-horizon version of the infimum problem 
that was derived in~\cite{SXZ}. Similar results hold for Problem \eqref{vsm2} (see Section~\ref{subsubsec:GBM} below for geometric Brownian motion).
\subsection{A generalised form of Problem \eqref{vsm2}}\label{sec:general:sup}
Consider the following generalisation of Problem~\eqref{vsm2}: for any $\alpha\geq0$ 
define the  value function
\begin{align}\label{vsma}\tag{SUP$_\alpha$}
V^{\mathrm{S},\alpha}_{\tau^\ast} := \sup_{\tau \in \mc T_{\mbf F}}  V^{\mathrm{S},\alpha}_{\tau},\quad V^{\mathrm{S},\alpha}_{\tau}:=
	\E\left[\te{-\a(\tau\wedge T_q)} \frac{S_{\tau\wedge T_q}}{S^*_{T_q}} \right].
\end{align}
The discount factor $\mathbf{\alpha}$ represents \textbf{investor's impatience} regarding the optimal selling rule. Note that
 taking $\alpha = 0$ recovers Problem \eqref{vsm2}.
 
We provide a generalised version of Theorem \ref{cor7}. From this point on, we will focus on the proof under this generalised version, see proof of Theorem~\ref{thm:22} in Section \ref{sec:supop} below.
\begin{theorem}\label{thm:sup:gen}
	Let Assumptions~\ref{As1}-\ref{As4} hold.
	Then Problem~\eqref{vsma} admits the solution:
	\begin{itemize}
		\item[(i)] If $\mu < (1 - \unl R)q + \alpha$,  then it is optimal to {\bf sell immediately}.
		\item[(ii)] If $\mu \geq (1 - \unl R)q + \alpha$ and  $\E\le[ \te{-\alpha T_q} \frac{S_{T_q}}{S^*_{T_q}}\ri]< \E\le[ \frac{S_0}{S^*_{T_q}}\ri]$
		then, for a unique level $b_*\in(0,\infty)$, it is optimal to {\bf sell}  {\bf at the first moment $S_t$ is greater than $\exp(-b_*)\, S^*_t$} (if that occurs before the time of default $T_q$).
		\item[(iii)] If $\mu \geq (1 - \unl R)q + \alpha$ and $\E\le[\te{-\alpha T_q}\frac{S_{T_q}}{S^*_{T_q}}\ri]\ge\E\le[\frac{S_0}{S^*_{T_q}}\ri]$,
		it is optimal to {\bf wait until default} $T_q$.
	\end{itemize}
\end{theorem}

 \subsection{Numerical Examples}\label{sec:ex}
 To conclude the exploratory analysis of our main results, we present numerical illustrations of the value function of Problems \eqref{vsm} and \eqref{vsm2}. Our goal is to illustrate the three possible strategies that might arise: sell immediately, hold until default, or follow a barrier strategy. As shown in Table \ref{TABLE} above, it is of particular interest to assess the effect of the drift parameter $\mu$ in the optimal strategy. To this end, for all the models considered here we will present a `phase-transition' diagram in terms of the drift to illustrate its effect on the optimal strategy.
 In addition, we will also compute the value function for various ranges of the drift parameter and present the optimal selling level when the barrier strategy is optimal.
 
 We stress  that the numerical computations presented are not limited to models where we can compute the $q$-scale function semi-explicitly, see Subsections \ref{Sec:CPP} and \ref{Sec:Temp:Stable}. In such cases where the $q$-scale function is not explicitly or even semi-explicitly available, we apply the algorithm from \cite{MVJ} to compute its approximation on compact intervals.  This algorithm  requires as its input the L\'evy triplet $(\overline \mu,\sigma^2,\nu)$ of $X$~\cite[Def.~8.2]{Sato} (if Laplace exponnet of $X$ is as in~\eqref{PSI}, then $\overline\mu=\mu+\kappa$) and is based on a probabilistic idea  of weak approximation and not on the numerical inversion of the Laplace transform in~\eqref{def:scale:fn}.  It turns out that the probabilistic approach   makes the algorithm, which we now describe, robust, numerically stable and easy to implement.
 
The algorithm in \cite{MVJ} approximates a $q$-scale functions $W^{(q)}$ for any $q\geq0$ (see Appendix~\ref{app:Scale_Fun} below for a definition of $W^{(q)}$) on  the grid $\{0\}\cup h\N$  in $\mbb R_+$ for any small $h>0$ as follows:
 \begin{enumerate}
 	\item[(i)]
    Fix $h>0$ and $M>0$. Set $V:=0$ if  $\nu(-1,0)<\infty$ or $V:=1$ if $\nu(-1,0)=\infty$. Compute \\
    $\sigma^2_h = \frac{1}{2h^2}\left(\sigma^2 + \int_{[-h/2,0)} y^2 \I_{[-V,0)}(y)\nu(\td y)\right)$ and\\
    $\overline \mu_h = \frac{\overline\mu}{2h} + \frac{1}{2} \sum_{k \in \N} k \nu\PAR{  \left[\left. (-k-1/2)h, (-k+1/2)h\right)\right.\cap [-V,0)}$.
 	\item[(ii)] Compute: $\gamma_h = \sigma^2_h + \I_{(0,\infty)}(\sigma^2) \overline\mu_h + \I_{\BRA{0}}(\sigma^2) 2\overline \mu_h$, $\gamma_{-h} = \sigma^2_h - \I_{(0,\infty)}(\sigma^2) \overline\mu_h + \nu(-\infty, -h/2]$ and
 		$\gamma_{-kh} = \nu(-\infty, -kh + h/2]$ for integers $k\geq 2$ satisfying $kh\in[0,M]$.
 	\item[(iii)] Initialise $W^{(q)}_h(0) = \frac{1}{h\gamma_h}$. For integers $k \in\N\cap[0,M/h]$  compute recursively
 	$$W^{(q)}_{h}(kh) = W^{(q)}_h(0)
     + \sum_{j=1}^{k}W^{(q)}_h((k-j)h)\frac{q+\gamma_{-jh}}{\gamma_h}.$$
 \end{enumerate}
 Under mild assumptions on the activity of $X$,~\cite[Thm~1.1]{MVJ} controls the error of the algorithm uniformly on compacts in $\mbb R_+$.
 The stability of this algorithm is due to the fact that it is a linear recursion with non-negative coefficients, explicit in the L\'evy triplet of $X$ (in terms of $\psi$ in~\eqref{PSI} of Section~\ref{Sec:Drift:Level}, we have $\overline \mu=\mu+\kappa$). Evaluation of the integrals with respect to this discretisation of $W^{(q)}$ amounts to scalar multiplication of vectors.  
 We refer the interested reader to \cite{MVJ} for the analysis of the stability and convergence speed of this algorithm. Equipped with this algorithm, accurate numerical solutions of Problem~\eqref{vsm} are available in practice where the L\'evy measure is estimated empirically from time series of returns,  e.g. \cite{Caruana, GS2010}.
 
Returning to the parametrisation in Section~\ref{Sec:Drift:Level}, the computation of the value function is as follows:
 \begin{enumerate}
 	\item compute the values $m_{\ast}$, $m_{\ast\ast}$ in Table \ref{TABLE}. If $\mu \leq m_{\ast}$ (resp. $\mu \leq m_{\ast\ast}$), then the optimal strategy in Problem~\eqref{vsm2} (resp.~\eqref{vsm}) is to sell immediately;
 	\item otherwise, compute $M_{\ast}, M_{\ast\ast}$ in Table~\ref{TABLE}. If $\mu \geq M_{\ast}$ (resp. $\mu \geq M_{\ast\ast}$), then the optimal strategy in Problem~\eqref{vsm2} (resp.~\eqref{vsm}) is to hold until default;
 	\item in the intermediate case, a barrier strategy is optimal. The optimal selling level is given by \eqref{eq:astar} (resp. \eqref{eq:b_star}) in Problem~\eqref{vsm} (resp.  Problem~\eqref{vsm2}). 
 \end{enumerate}
The critical level in~\eqref{eq:b_star} of Problem~\eqref{vsm2} is given by an explicit formula in terms of the Laplace exponent $\psi$ and its the right inverse $\Phi$; whereas the critical level in~\eqref{eq:astar} of Problem~\eqref{vsm}
    requires the algorithm in~\cite{MVJ} described above.
 Specifically, for the computation of the optimal selling level in \eqref{eq:astar}, it suffices to  evaluate the function $a \mapsto \int_{[0,a]} \ovl I(z) W^{(q)}(\td z)$ numerically and find its root via bisection. Since the algorithm above~\cite{MVJ} produces a numerical approximation of the scale function $W^{(q)}$ on a grid of step size $h>0$ on a compact interval and the function $\ovl I(z)$ in~\eqref{bI} below is a liner combination of exponentials, the problem is reduced to a scalar multiplication of vectors. 

 Finally we remark that the explicit form of the value function for both problems \eqref{vsm} and \eqref{vsm2}, plotted in the Subsections~\ref{subsubsec:GBM},~\ref{Sec:CPP} and~\ref{Sec:Temp:Stable}, is given in Theorems \ref{thmI} and \ref{thm:22} below, respectively.
 
\subsubsection{Geometric Brownian motion model} \label{subsubsec:GBM}
\begin{figure}[h]
	\begin{subfigure}{0.45\textwidth}
		\centering
		\includegraphics[scale=0.5]{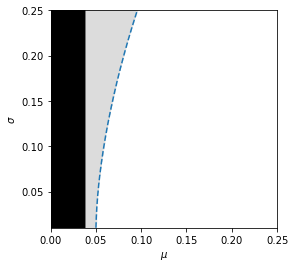}
		\caption{Problem \eqref{vsm2}}
		\label{Fig:BM:SUP}
	\end{subfigure}
	\begin{subfigure}{0.45\textwidth}
		\centering
		\includegraphics[scale=0.5]{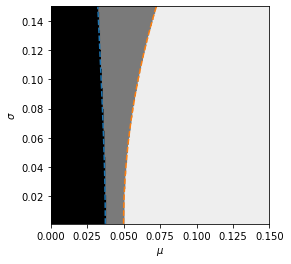}
		\caption{Problem \eqref{vsm}}
		\label{Fig:BM:INF}
	\end{subfigure}
	\caption{Phase transition diagrams of Problems \eqref{vsm} and \eqref{vsm2}. In both diagrams, the region with the  darkest shade corresponds to values of $\mu$ and $\sigma$ where it is optimal to sell immediately, the region with the lightest shade corresponds to parameter values where it is optimal to hold the stock until default; whereas the middle region corresponds to values where it is optimal to follow a barrier strategy. In Figure~\ref{Fig:BM:SUP}, the dashed blue curve is the solution of the equation $\mu = M_{\ast}$. In Figure~\ref{Fig:BM:INF}, the dashed blue (resp. orange) curve solves $\mu=m_{\ast\ast}$ (resp. $\mu=M_{\ast\ast}$). See Table~\ref{TABLE} for the dependence of $M_*,m_{**}$ and $M_{**}$ on $\sigma$ and note that $m_*$ (in Problem \eqref{vsm2}) is constant in $\sigma$. The remaining parameters are $\ovl R = \unl R = 0.75$, and $q = 0.15$.}
	\label{Fig:BM:Phase}
\end{figure}

\begin{figure}[h]
	\begin{subfigure}{0.3\textwidth}
		\includegraphics[scale=0.35]{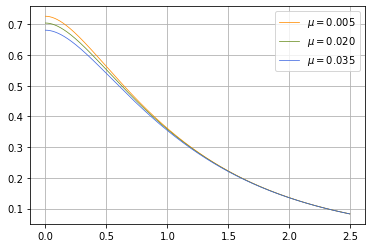}
		\caption{Sell immediately}
		\label{BM:Sell}
	\end{subfigure}
	\begin{subfigure}{0.3\textwidth}
		\includegraphics[scale=0.35]{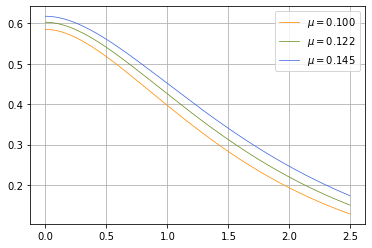}
		\caption{Hold until default}
		\label{BM:Hold}
	\end{subfigure}
	\begin{subfigure}{0.3\textwidth}
		\includegraphics[scale=0.35]{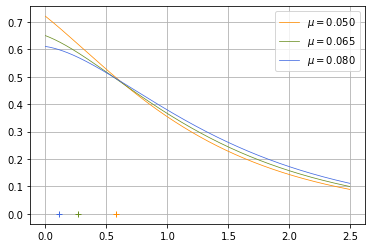}
		\caption{Sell at first drawdown time}
		\label{BM:Barrier}
	\end{subfigure}
	\caption{Optimal strategies for Problem \eqref{vsm2} driven by Geometric Brownian motion~\eqref{linBM} depend on the value of $\mu$. In particular, in Figure~\ref{BM:Barrier}, the \textbf{optimal barrier} is marked as a \textbf{cross} on the abscissa, which represents  the initial value $\log (S^*_0/S_0)$ (cf., reflected L\'evy process~\eqref{y} below). The remaining parameter values are set as $\sigma = 0.25, \unl R = 0.75$, and $q = 0.15$.}
	\label{Fig:BM:Value}
\end{figure}

\begin{figure}[h]
	\begin{subfigure}{0.3\textwidth}
		\includegraphics[scale=0.35]{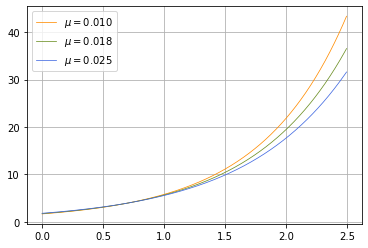}
		\caption{Sell immediately}
		\label{BM:Inf:Sell}
	\end{subfigure}
	\begin{subfigure}{0.3\textwidth}
		\includegraphics[scale=0.35]{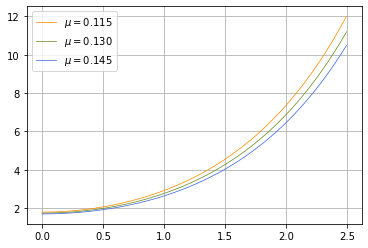}
		\caption{Hold until default}
		\label{BM:Inf:Hold}
	\end{subfigure}
	\begin{subfigure}{0.3\textwidth}
		\includegraphics[scale=0.35]{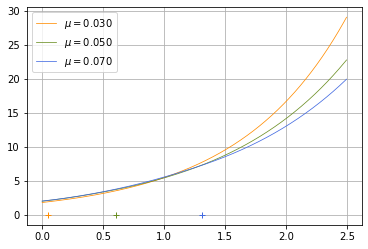}
		\caption{Sell at first crossing time}
		\label{BM:Inf:Barrier}
	\end{subfigure}
	\caption{Optimal strategies for Problem \eqref{vsm} driven by Geometric Brownian motion~\eqref{linBM} depend on the value of $\mu$. In particular, in Figure~\ref{BM:Inf:Barrier}, the \textbf{optimal barrier} is marked as a \textbf{cross} on the abscissa, which represents  the initial value $\log (S^*_0/S_0)$ (cf., reflected L\'evy process~\eqref{y} below). The remaining parameter values are set as $\sigma = 0.25, \ovl R  = 0.75$ and $q = 0.15$.}
	\label{Fig:BM:INF:Value}
\end{figure}

Under the geometric Brownian motion model with drift 
$\mu\in\mbb R$ and volatility $\sigma>0$, the log-price is given by the linear Brownian motion with drift
\begin{equation}\label{linBM}
	X_t = X_0 + \le(\mu - \frac{\sigma^2}{2}\ri)t + \sigma W_t, \q t\ge 0.
\end{equation}
Figure \ref{Fig:BM:Phase} provides phase transition diagrams for the problems \eqref{vsm2} and \eqref{vsm}, indicating the effect of the model parameters $\mu$ and $\sigma$ with respect to the possible optimal strategy.
Figure~\ref{Fig:BM:Value} (resp.~\ref{Fig:BM:INF:Value}) plots the value function in Theorems~\ref{thm:22} (resp.~\ref{thmI}) below of Problem \eqref{vsm2} (resp.~\eqref{vsm}), for various levels of drift $\mu$ exhibiting all three optimal selling strategies in Table \ref{TABLE} above.  
\subsubsection{A jump-diffusion model with hyperexponential jumps jumps}\label{Sec:CPP}
\begin{figure}[h]
	\begin{subfigure}{0.45\textwidth}
		\centering
		\includegraphics[scale=0.5]{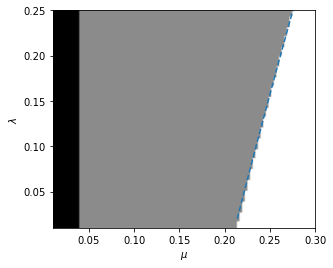}
		\caption{Problem \eqref{vsm2}}
		\label{Fig:Kou:SUP}
	\end{subfigure}
	\begin{subfigure}{0.45\textwidth}
		\centering
		\includegraphics[scale=0.5]{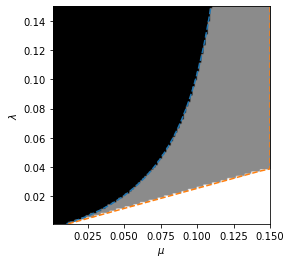}
		\caption{Problem \eqref{vsm}}
		\label{Fig:Kou:INF}
	\end{subfigure}
	\caption{Phase transition diagrams of the Problems \eqref{vsm} and \eqref{vsm2}. In both diagrams, the region with the darkest shade corresponds to values of $\mu$ and $\lambda$ where it is optimal to sell immediately, the region with the lightest shade corresponds to parameter values where it is optimal to hold the stock until default; whereas the middle region corresponds to values where it is optimal to follow a barrier strategy. In Figure~\ref{Fig:Kou:SUP}, the dashed blue line  is the solution of the equation $\mu = M_{\ast}$. In Figure~\ref{Fig:Kou:INF}, the dashed blue (resp. orange) curve solves $\mu=m_{\ast\ast}$ (resp. $\mu=M_{\ast\ast}$). See Table~\ref{TABLE} for the dependence of $M_*,m_{**}$ and $M_{**}$ on $\lambda$ and note that $m_*$ (in Problem \eqref{vsm2}) is constant in $\lambda$. The remaining parameter values are set as $\sigma = 0.015 \text{ for the Problem \eqref{vsm}}, \sigma = 0.5 \text{ for the Problem \eqref{vsm2}}, \ovl R=0.95, \unl R = 0.75$, and  $q = 0.15$.}\label{Fig:Kou:Diagram}
\end{figure}

Let the log-price process $X$  equal
\begin{equation}
    \label{eq:compPoiss}
X_t = X_0 + \le(\mu - \kappa \ri) t +\sigma W_t - 
\sum_{n=1}^{N_t} \xi_n, \q t\geq 0,
\end{equation}
 where $N$ is a Poisson process with rate $\lambda>0$, $J(1)$ as in \eqref{PSI}, $\kappa = J(1) - \frac{\sigma^2}{2}$, and $(\xi_n)_{n\in\N}$ are IID positive random variables 
following a hyperexponential distribution, i.e. $\xi_1$ is distributed as a mixture of exponential random variables (the L\'evy measure $\nu$ equals the law of $-\xi_1$ and, if $N_t=0$, the sum in~\eqref{eq:compPoiss} is defined to be zero), and $W$ is a standard Brownian motion independent of $N$ and the sequence $(\xi_n)_{n\in\N}$. Throughout these experiments, for the hyperexponential distribution we fix the mixing rates $p_1 = 0.5, p_2 = 0.5, p_3 = 0.1$ and the corresponding jump rates $\eta_1 = 1.15, \eta_2 = 1.5, \eta_3 = 1.25$.\\
We first identify the regions in the parameter space where it is optimal to sell immediately, hold the stock until default or follow a barrier strategy in terms of the drift parameter $\mu$ and the jump frequency $\lambda$.  In Figure~\ref{Fig:Kou:Diagram} we plot phase transition diagrams for  Problems~\eqref{vsm2} and~\eqref{vsm}, indicating the effect of model parameters on the possible optimal strategies.

\begin{figure}[h]
	\begin{subfigure}{0.3\textwidth}		\includegraphics[scale=0.35]{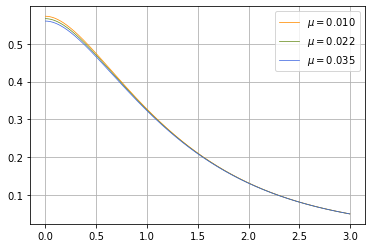}
		\caption{Sell immediately}
		\label{Kou:SUP:Sell}
	\end{subfigure}
	\begin{subfigure}{0.3\textwidth}
		\includegraphics[scale=0.35]{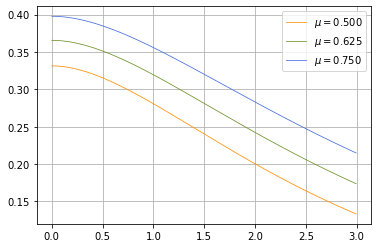}
		\caption{Hold until default}
		\label{Kou:SUP:Hold}
	\end{subfigure}
	\begin{subfigure}{0.3\textwidth}
		\includegraphics[scale=0.35]{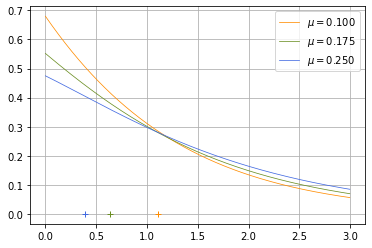}
		\caption{Sell at first crossing time}
		\label{Kou:SUP:Barrier}
	\end{subfigure}
	\caption{Optimal strategies for Problem \eqref{vsm2} driven by a compound Poisson process with hyperexponential jumps in~\eqref{eq:compPoiss} depend on the value of $\mu$. In particular, in Figure~\ref{Kou:SUP:Barrier}, the \textbf{optimal barrier} is marked as a \textbf{cross} on the abscissa, which represents the initial value $\log (S^*_0/S_0)$ (cf., reflected L\'evy process~\eqref{y} below). The remaining parameters are $\sigma = 0.5, \lambda = 1.0, \unl R = 0.75$, and $q = 0.15$.}
	\label{Fig:Kou:SUP:Value}
\end{figure}

\begin{figure}[h]
	\begin{subfigure}{0.3\textwidth}
		\includegraphics[scale=0.35]{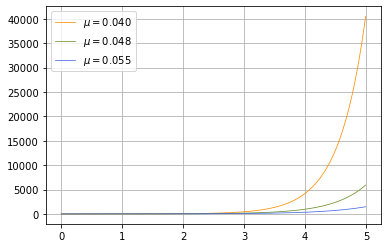}
		\caption{Sell immediately}
		\label{Kou:INF:Sell}
	\end{subfigure}
	\begin{subfigure}{0.3\textwidth}
		\includegraphics[scale=0.35]{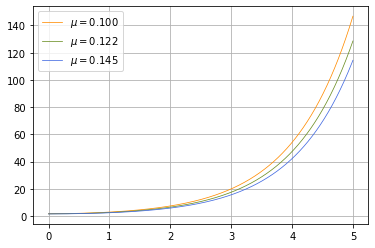}
		\caption{Hold until default}
		\label{Kou:INF:Hold}
	\end{subfigure}
	\begin{subfigure}{0.3\textwidth}
		\includegraphics[scale=0.35]{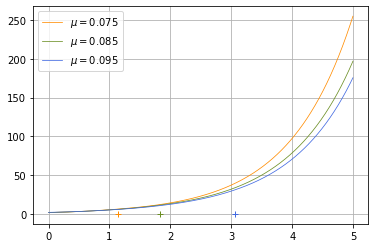}
		\caption{Sell at first crossing time}
		\label{Kou:INF:Barrier}
	\end{subfigure}
	\caption{Optimal strategies for Problem \eqref{vsm} driven by a compound Poisson process with hyperexponential jumps in~\eqref{eq:compPoiss} depend on the value of $\mu$. In particular, in Figure~\ref{Kou:INF:Barrier}, the \textbf{optimal barrier} is marked as a \textbf{cross} on the abscissa, which represents the initial values $\log (S^*_0/S_0)$ (cf., reflected L\'evy process~\eqref{y} below). The remaining parameters are $\sigma = 0.015, \lambda = 0.025, \ovl R = 0.95$, and $q = 0.15$.}
	\label{Fig:Kou:INF:Value}
\end{figure}

Regarding the value function, in Figure \ref{Fig:Kou:SUP:Value} we have computed the value function for different value of $\mu$, thus exhibiting the possible optimal selling strategies: (i) Sell immediately (Figure \ref{Kou:SUP:Sell}); (ii) Hold the stock until default (Figure \ref{Kou:SUP:Hold}); (iii) Sell at the first time that $\frac{S^\ast_t}{S_t}$ falls below the level $\exp{(b_*)}$ (Figure \ref{Kou:SUP:Barrier}). Similarly, in Figure \ref{Fig:Kou:INF:Value} we have computed the value function for different values of $\mu$ to illustrate the optimal selling strategies.
\subsubsection{Carr-Wu model}\label{Sec:Temp:Stable}
We considered a spectrally negative tempered stable process $X$  (also known as the Carr-Wu model~\cite{CarrWu})  with the stability parameter $\beta \in (1,2)$ and tempering parameter $A>0$. In the context of the representation of the log-spot $X$ in Section~\ref{Sec:Drift:Level} above, we have
$X_t=X_0+t(\mu  -J(1)) + L_t$, where  the pure-jump L\'evy process $L$ has L\'evy measure
\[
\nu(\td x) = \frac{\te{A x}}{|x|^{1+\beta}}\td x, \quad x \in (-\infty, 0),
\]
making $J(\theta)$ in~\eqref{PSI} equal
$J(\theta)=\Gamma(-\beta)\left((A+\theta)^{\beta}-A^{\beta}\right)$ for $\theta>-A$.

\begin{figure}[h]
	\begin{subfigure}{0.45\textwidth}
		\centering
		\includegraphics[scale=0.45]{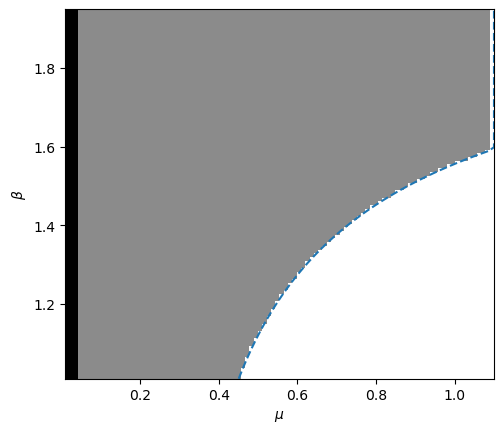}
		\caption{Problem \eqref{vsma}}
		\label{Fig:Tempered:SUP}
	\end{subfigure}
	\begin{subfigure}{0.45\textwidth}
		\centering
		\includegraphics[scale=0.45]{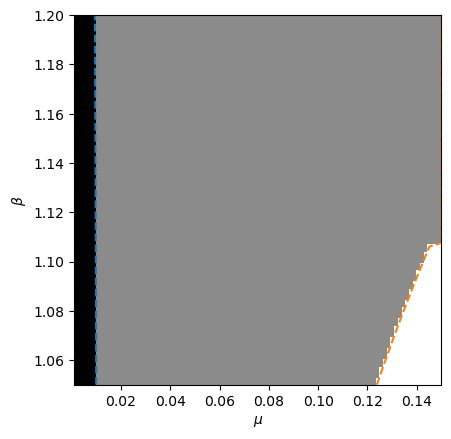}
		\caption{Problem \eqref{vsm}}
		\label{Fig:Tempered:INF}
	\end{subfigure}
	\caption{Phase transition diagrams of the Problems \eqref{vsm} and \eqref{vsm2}. In both diagrams, the region with the darkest shade corresponds to values of $\mu$ and $\beta$ where it is optimal to sell immediately, the region with the lightest shade corresponds to parameter values where it is optimal to hold the stock until default; whereas the middle region corresponds to values where it is optimal to follow a barrier strategy. In Figure~\ref{Fig:Tempered:SUP}, the dashed blue line  is the solution of the equation $\mu = M_{\ast}$.  In Figure~\ref{Fig:Tempered:INF},  
    the dashed blue (resp. orange) line  is the solution of the equation $\mu = m_{\ast\ast}$ (resp. $\mu=M_{\ast\ast}$).
    See Table~\ref{TABLE} for the dependence of $M_*$ and $M_{**}$ on the stability index $\beta$ (through the Laplace exponent of $X$) and note that $m_*$ in Problem \eqref{vsm2} is  constant in $\beta$. For Problem~\eqref{vsm2}, the remaining parameter values are $A=1, \, \unl R = 0.75, $ and $q=0.15$ ;  for Problem~\eqref{vsm} the remaining parameter values are $A=10,\, \ovl R=0.95$ and $q = 0.15$.
    Due to the large value of the tempering parameter and the chosen scale of the drift $\mu$, Figure~\ref{Fig:Tempered:INF} appears to suggest that $m_{\ast\ast}$ is constant in $\beta\in[1.05,1.2]$, which is not the case.}\label{Fig:Tempered:Diagram}
\end{figure}

As opposed to the classical stable model, the tempering guarantees that $\psi(-1) < \infty$, hence the problem \eqref{vsm} admits non-trivial solutions.
We start our analysis by identifying the regions where it is optimal to sell immediately, hold the stock until default, or follow a barrier strategy, in terms of the model parameters and in accordance with Table~\ref{TABLE}. In Figure~\ref{Fig:Tempered:Diagram}, we illustrate the effect of the drift $\mu$ and the stability parameter to determine the possible optimal strategies. 

\begin{figure}[h]
	\begin{subfigure}{0.3\textwidth}
		\includegraphics[scale=0.35]{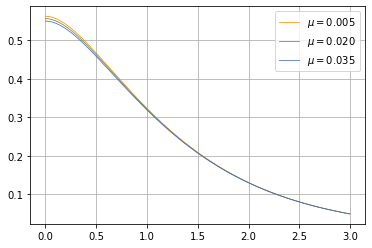}
		\caption{Sell immediately}
		\label{Stable:Sell}
	\end{subfigure}
	\begin{subfigure}{0.3\textwidth}
		\includegraphics[scale=0.35]{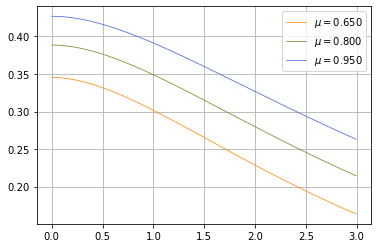}
		\caption{Hold until default}
		\label{Stable:Hold}
	\end{subfigure}
	\begin{subfigure}{0.3\textwidth}
		\includegraphics[scale=0.35]{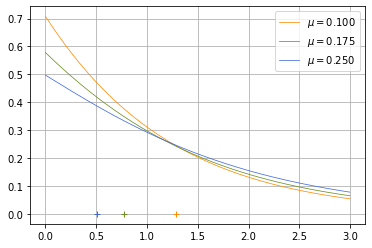}
		\caption{Sell at first crossing time}
		\label{Stable:Barrier}
	\end{subfigure}
	\caption{Optimal strategies for Problem \eqref{vsm2} driven by a tempered stable process, the optimal strategy depends on the value of $\mu$. In particular, in Figure~\ref{Stable:Barrier} the optimal barrier is marked as a cross. On the abscise we represent the initial value of the reflected L\'evy process~\eqref{y}. The remaining parameters as set as $\beta=1.25$, $A=1$, $\unl R=0.75$, and $q=0.15$.}
	\label{Fig:Stable:Value}
\end{figure}

\begin{figure}[h]
	\begin{subfigure}{0.3\textwidth}
		\includegraphics[scale=0.35]{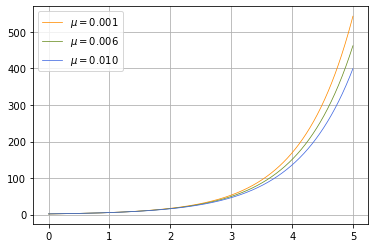}
		\caption{Sell immediately}
		\label{Stable:INF:Sell}
	\end{subfigure}
	\begin{subfigure}{0.3\textwidth}
		\includegraphics[scale=0.35]{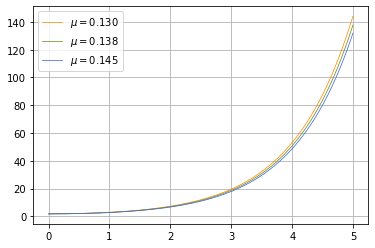}
		\caption{Hold until default}
		\label{Stable:INF:Hold}
	\end{subfigure}
	\begin{subfigure}{0.3\textwidth}
		\includegraphics[scale=0.35]{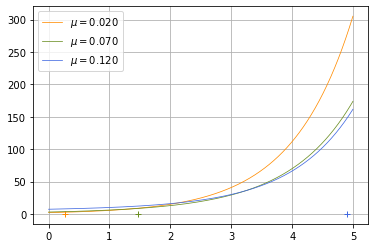}
		\caption{Sell at first crossing time}
		\label{Stable:INF:Barrier}
	\end{subfigure}
	\caption{Optimal strategies for Problem~\eqref{vsm} driven by a tempered stable process, the optimal strategy depends on the value of $\mu$. In particular, in Figure~\ref{Stable:INF:Barrier} the \textbf{optimal barrier} is marked as a \textbf{cross}. On the abscise we represent the initial value of the reflected L\'evy process \eqref{y}.  The stability parameter equals $\beta = 1.1$, the tempering is $A = 10$ and $\ovl R = 0.95$, $q = 0.15$.}
	\label{Fig:Stable:INF:Value}
\end{figure}

 In accordance with Table \ref{TABLE}, in Figure~\ref{Fig:Stable:Value} we have computed the solution of the problem \eqref{vsm2} according to different values of $\mu$ to illustrate the possible regimes, as described in Theorem \ref{thm:22}.
On the other hand, for the analysis of the problem \eqref{vsm} we took the stability parameter $\beta = 1.1$ with an exponential tempering $A = 10$, in addition we used $\ovl R = 0.95$ and $q = 0.15$. In Figure~\ref{Fig:Stable:INF:Value} we have plotted the value function of the problem \eqref{vsm} for various values of $\mu$, to illustrate the three possible optimal strategies that may arise. These values of $\mu$ are in agreement with what was reported in Table \ref{TABLE}. 

\section{Markovian projection}\label{sec:MP}
The first step in the analysis of the stochastic optimisation problems~\eqref{vsm} and~\eqref{vsma} 
is to represent them  as optimal stopping problems with pay-offs that
are a function of the two-dimensional process $(\te{X},\te{X^*})$
with state space 
$\mbb D:=\{(s,m)\in \mbb R^2: 0< s\leq m\}$ (by definition~\eqref{eq:Model} and~\eqref{y} below, we have $\te{X_0}=S_0$ and $\te{X_0^*}=M_0=S^*_0$).
\begin{lemma} 
\label{lem:Projection}
Let $q>0$, $\alpha\ge 0$ and $\gamma:= \a + q$. Define the L\'evy process $\tilde X:=X-X_0$ started at zero (where $X$ is as in Assumption~\ref{As2}), recall the random recovery rate $\rho$ satisfying 
$\unl R=\E[\rho]\in(0,1]$
in~\eqref{vsma} and 
$\ovl R=1/\E[\rho^{-1}]\in(0,1]$
in~\eqref{vsm} by Assumption~\ref{As4}. Define
the functions $\ovl G, \unl G, \ovl H, \unl H: \mbb D\to\mbb R$
 by
\begin{align}
\ovl G(s,m) &:= \int_0^\infty q\te{-qt} \E\le[\frac{m}{s}\vee
\sup_{u\in[0,t]}\te{\tilde X_u}\ri]\td t, \notag\\ \ovl H(s,m) &:= \frac{q}{\ovl R}\, \frac{m}{s},\label{eq:G1}\\
\unl G(s,m) &:= \int_0^\infty q\te{-qt} \E\le[\frac{s}{m}\wedge
\inf_{u\in[0,t]}\te{-\tilde X_u}\ri]\td t,\notag \\ \unl H(s,m) &:= {q}{\unl R}\, \frac{s}{m}.\label{eq:G2}
 \end{align}
For any stopping time $\tau \in \mathcal{T}_{\mbf F}$ (where $\mbf F$ is the natural filtration of $X$, see page~\pageref{page:filtration_X} for details), 
 the corresponding payoff functions in  Problems~\eqref{vsm} and~\eqref{vsma} satisfy:
\begin{align}
\label{eq:Vt}
V^{\mathrm I}_{\tau}(s,m) = \E_{s,m}&\le[\te{-q\tau} \ovl G(\te{X_{\tau}},\te{X_{\tau}^*}) \ri.\\
+ &\le. 
\int_0^{\tau}  \te{-q t}\ovl H(\te{X_t},\te{X_t^*})\td t\ri], \notag
\\
V^{\mathrm{S},\alpha}_{\tau}(s,m) = \E_{s,m}&\le[\te{-\gamma\tau} \unl G(\te{X_{\tau}},\te{X_{\tau}^*}) \ri.  \label{eq:Vbt}\\
+ &\le. \int_0^{\tau}  \te{-\gamma t}\unl H(\te{X_t},\te{X_t^*})\td t\ri].\notag
\end{align}
\end{lemma}

\begin{proof}{Proof} Note that 
the value $V^{\mathrm I}_{\tau}$ in~\eqref{vsm} is by definition a function of $S$ and $S^*$, see~\eqref{eq:Model}, a function $V^{\mathrm I}_{\tau}(s,m)$ of $S_0=s$ and $S^*_0=m$.
Decompose $V^{\mathrm I}_{\tau}(s,m) =\E\le[\frac{S^*_{T_q}}{S_{\tau}}\I_{\{\tau < T_q\}}\ri] + \E\le[\frac{S^*_{T_q}}{S_{T_q}}\I_{\{\tau\ge T_q\}}\ri] 
= I_1 + I_2$ 
as the sum of the two expectations 
corresponding to the events $\{\tau < T_q\}$ and $\{\tau \geq T_q\}$, respectively. 
Since 
 $T_q$ is independent of  the random element $(X,\tau,\rho)$ by Assumption~\ref{As1} and exponentially distributed by~\ref{As3}, definition~\eqref{eq:Model} of the model $S$, the fact that $S_{t-}=S_t$ a.s. for any $t>0$ and Fubini's theorem yield
$$
I_2 = \int_0^\infty q\te{-qt} \E_{s,m}\le[\frac{\te{X_t^*}}{\ovl R \te{X_t}}  \mbf I_{\{t \leq \tau\}}\ri]\td t =\E_{s,m}\le[\int_0^\tau q\te{-qt}\frac{\te{X_t^*}}{\ovl R \te{X_t}}\td t\ri]
= \E_{s,m}\le[\int_0^\tau \te{-qt} \ovl H(\te{X_t}, \te{X_t^*})\td t\ri].
$$

Consider now $I_1=\E\le[\frac{S^*_{T_q}}{S_{\tau}}\I_{\{\tau < T_q\}}\ri]$. The independence of $T_q$ and the random element $(X,\tau,\rho)$, 
the decomposition $S^*_{t} = S^*_r\vee \sup_{r\leq u\leq t} S_u$  
(for any fixed $t>0$ and $r\in[0,t]$), the fact $S^\ast_{T_q-}=S^\ast_{T_q}$ (since $X^\ast$ is continuous)
and the strong Markov property of $X$ with respect to its natural filtration $\mbf F$
imply
$$
  I_1 = \E\le[\int_{\tau}^\infty q\te{-qt}\frac{S^*_t}{S_{\tau}}\td t\ri]
  = \E_{s,m}\le[ \int_{\tau}^\infty q\te{-qt}  \E\le[\frac{\te{X^*_\t}}{\te{X_\t}}\vee\sup_{\t\leq u\leq t} \te{X_u-X_\t}\bigg|\mc F_\tau\ri] \td t \ri]
= \E_{s,m}\le[\te{-q\tau} \ovl G(\te{X_{\tau}},\te{X_{\tau}^\ast}) \ri].
$$
The proof of \eqref{eq:Vbt} is similar and omitted. \halmos
\end{proof}

By virtue of the stationarity and independence of
the increments of $X$, the stochastic optimisation 
problems \eqref{vsm} and \eqref{vsma} can be reduced to 
one-dimensional Markovian optimal stopping problems 
that are formulated in terms of the reflected process $Y =
(Y_t, t\ge 0)$ of $X$ at its supremum $X^*$:
\begin{equation}\label{y}
Y_t := X^*_t - X_t, \qquad X^*_t = \sup_{u\in[0,t]} X_u\vee
y,\q X_0=x,
\end{equation}
with $X_0^* = y$ larger than or equal to the initial value $X_0=x$. Note in particular that  $Y_0=y-x\geq0$.
By definition of the model~\eqref{eq:Model},  the processes $Y$ and $(S,S^*)$ satisfy the relation 
\begin{equation}
\frac{S^*_t}{S_t} = \te{Y_t},\qquad\text{for $t\in[0,T_q)$,}
\end{equation}
where we have used the identification $ \frac{M_0}{S_0} = \te{y-x} $.
In the sequel either $\P_{s,m}$ or $\P_{x,y}$ will be used to denote 
the measure $\P$ conditioned on the event $\{(S_0,S^*_0)=(s,m)\} = \{(X_0,X_0^*)= (x,y)\}$.
Observe that the law of the process $Y$ defined in \eqref{y} is the same under the
measures $\P_{x,y}$ and $\P_{y-x,0}$. In what follows,  will simply the notation by dropping the 
subscript $0$ when no confusion is possible: $\P_{z}:=\P_{z,0}$ for any $z\in[0,\infty)$.
\begin{lemma}\label{lem:optstop} Let $q>0$ and $\gamma=\a+q$ and pick
$(S_0, M_0)\in\mbb D$. Setting $y_0:=\log (M_0/S_0)>0$, the value functions in Problems~\eqref{vsm} and~\eqref{vsma} are as follows:
\begin{equation}
\label{eq:vi}
 V^{\mathrm I}(S_0,M_0)=
\begin{cases}
\inf_{\tau\in\mc T_{\mbf F}}\ovl F_{\tau}(y_0), & \Phi(q)>1\\
\infty, & \Phi(q)\leq 1
\end{cases}
\end{equation}
\begin{equation}\label{eq:vs}
V^{\mathrm{S},\alpha}(S_0,M_0)= \sup_{\tau\in\mc T_{\mbf F}}\unl F_{\tau}(y_0),
\end{equation}
where $\mc T_{\mbf F}$ is the family of stopping times in the completed  filtration $\mbf F$ 
generated by 
$X$  and for $Y_0=y\geq0$ and any $z\geq0$ we define
\begin{align}
\ovl F_{\tau}(y) &:= \E_y\le[\te{-q\tau}\ovl g(Y_\tau) + \int_0^\tau
\te{-q t}\ovl h(Y_t)\td t\ri],\notag\\
\unl F_{\tau}(y) &:= \E_y\le[\te{-\gamma\tau}\unl g(Y_\tau) + \int_0^\tau
\te{-\gamma t}\unl h(Y_t)\td t\ri],\notag\\ \label{eq:ghhh}
\ovl g(z) &:= \te{z} + (\Phi(q)-1)^{-1}\exp((1 -
\Phi(q)) z), \\ \ovl h(z) &:=\frac{q}{\ovl R}\te{z},\notag\\ \label{eq:ghhh2}
\unl g(z) &:= \te{-z} - (\Phi(q)+1)^{-1}\exp(-(1 +
\Phi(q)) z), \\ \unl h(z) &:= {q}{\unl R}\te{-z}.\notag
\end{align}
\end{lemma}

\begin{proof}{Proof}
Recall that the default time $T_q\sim \mathrm{Exp}(q)$ is independent of $X$.
By~\cite[Cor VII.2]{bert96}, if $X^*_0=X_0$, the law of  $X^*_{T_q}-X_0$ satisfies
\begin{equation}\label{WH1}
\E\left[\exp\{s (X^*_{T_q}-X_0)\}\right] = \frac{\Phi(q)}{\Phi(q) - s}, \q s< \Phi(s).
\end{equation}
Assume $\Phi(q)>1$.  In view of \eqref{eq:G1} and~\eqref{eq:Vt}, in order to verify that $V^{\mathrm I}(S_0,M_0)$ 
takes the  stated form, it remains to note 
that, in view of the fact $X^*_{T_q}-X_0\sim \mathrm{Exp}(\F(q))$ (see \eqref{WH1}), it follows
\begin{align}\label{eq:oG}
\ovl G(S_0, M_0) &= \E\le[\te{y_0} \vee \te{X^*_{T_q}-X_0}\ri]\\
&= \int_0^\infty \Phi(q)\te{-\Phi(q)z}(\te{y_0} \vee \te{z})\td z \notag\\
&= \te{y_0} \int_0^{y_0} \Phi(q)\te{-\Phi(q) z}\td z \notag \\ & \q + \int_{y_0}^\infty
\Phi(q)\te{(1-\Phi(q))z}\td z = \ovl g(y_0).\nonumber
\end{align}
In the case $\Phi(q)\leq 1$, the identity \eqref{WH1} implies 
that the expectation in \eqref{eq:oG} is infinite. 
In view of \eqref{eq:G2} and \eqref{eq:Vbt}, the form of $V^{\mathrm{S},\alpha}$ follows 
by a calculation similar to the one in \eqref{eq:oG}. \halmos
\end{proof}

Denote by $\ovl F(y_0) := \inf_{\tau\in\mc T_{\mbf F}}\ovl F_{\tau}(y_0)$ and by $\unl F(y_0) := \sup_{\tau\in\mc T_{\mbf F}}\unl F_{\tau}(y_0)$, for all $y_0 \in \R$. The solutions of the two optimal 
stopping problems stated in Lemma~\ref{lem:optstop} 
are given by pairs $(\unl f,\tau_*)$ and $(\ovl f,\tau^*)$ 
of real-valued functions  and $\mbf F$-stopping times satisfying
$$
\unl F(y) = \unl F_{\tau_*}(y) = \unl f(y), 
\quad \ovl F(y) = \ovl F_{\tau^*}(y) = \ovl f(y), \q y\in\mbb R_+.
$$
In the next sections we identify the solutions of these two optimal 
stopping problems.

\section{The HJB equations and verification}\label{sec:HJB}
In this section we establish by standard arguments a verification result for the 
two optimal stopping problems stated in Lemma~\ref{lem:optstop}.
We derive  explicit   solutions of the two problems 
by solving these HJB equations in Sections~\ref{sec:sol} and \ref{sec:supop} below.

According to the general theory of optimal stopping (e.g.~\cite{PesShir}), 
the optimal stopping times 
in the two optimal stopping problems stated in Lemma~\ref{lem:optstop} are given by
$\unl\tau = T_*(\unl F)$ and $\ovl\tau = T^*(\ovl F)$, where,
for any given function $f:\mbb R_+\to\mbb R$ 
the $\mbf F$-stopping times $T^*(f)$ and $T_*(f)$ are given by
\[
T^*(f) = \inf\{t\in\mbb R_+: Y_t \in \ovl{\mbb S}_f\},
\]
where $\ovl{\mbb S}_f = \{x>0: f(x) = \ovl g(x)\}$; and, 
\[
T_*(f) = \inf\{t\in\mbb R_+: Y_t \in \unl{\mbb S}_f\},
\]
with $\unl{\mbb S}_f = \{x>0: f(x) = \unl g(x)\}.$
We identify the optimal value functions $\unl F$ and $\ovl F$ by solving the HJB equations associated to the optimal stopping problems in Lemma~\ref{lem:optstop}:
for  all $x>0$,
\begin{align}
\label{HJBI}
\min\{\Gamma f(x) - q f(x) + \ovl h(x), \ovl g(x)-f(x)\} &= 0, \\
\label{HJBII}
\max\{\Gamma f(x) - \gamma f(x) + \unl h(x), \unl g(x) - f(x)\} &= 0,
\end{align}
with boundary condition $f'(0+) = 0$, where  $\ovl h,\ovl g, \unl h,\unl g$ are in~\eqref{eq:ghhh}-\eqref{eq:ghhh2} and the operator
$\Gamma$ is given by
\begin{align}
\Gamma f(x) = &  \frac{\sigma^2}{2}f''(x) - (\mu+\kappa) f'(x) \notag \\  + 
\int_{(0,\infty)} & [f(x+y) - f(x) - y f'(x) \mathbf{I}_{\lbrace 0 < y \leq 1 \rbrace}]\WH\nu(\td y), \label{eq:Gf}
\end{align}
with $\WH\nu$ the L\'{e}vy measure of $-X$, i.e.,  a measure 
on $(\mbb R_+,\mc B(\mbb R_+))$ defined in
terms of $\nu$ by $\WH\nu(z,\infty)=\nu(-\infty,-z)$ for $z>0$. 
We note that the action of the infinitesimal generator of the Feller process $Y$ in~\eqref{y}
on any function $f$ in the set $\mc C = \{f\in C^2_c(\mbb R_+): f'(0+) =
0\}$, where $C^2_c(\mbb R_+)$ denotes the set of twice-differentiable real-valued functions on $\mbb R_+$ with compact support, coincides with $\Gamma f$ (this result follows by a line of reasoning that is analogous 
to the proof of \cite[Thm. 31.5]{Sato}).  
The following verification result guarantees that the HJB equations in~\eqref{HJBI} and \eqref{HJBII}
each admit a unique solution in a specified class of regular functions, which is equal to the value function $\unl F$ and $\ovl F$, respectively.
\begin{theorem}\label{thm:ver}
Let $L\subset\mbb R_+$ be a  finite set and
let $f:\mbb R_+\to\mbb R$ be element of 
$C^2(\mbb R_+\backslash L)\cap C^1(\mbb R_+)$ if $X$ has unbounded variation,
and element of $C^1(\mbb R_+\backslash L)\cap C^0(\mbb R_+)$ if $X$ has bounded variation.
\BI
\im[(i)] Let $\Phi(q)>1$ and assume $\sup_{x\in\mbb R_+}|f(x)\te{-x}|$ is finite.
Suppose that $f$ satisfies Eqn.~\eqref{HJBI} in distributional sense. Then 
it holds $\ovl F = f$ and $\tau^* = T^*(f)$ is an optimal stopping time.
\im[(ii)] Assume that $f$ is bounded.
Suppose that $f$ satisfies Eqn.~\eqref{HJBII} in distributional sense.
Then it holds $\unl F = f$ and $\tau_* = T_*(f)$  is an optimal stopping time. 
\EI
\end{theorem}
The proof of the theorem relies on the following auxiliary result:
\begin{lemma}\label{lem:UIV}
\BI\im[(i)] Let $f$ satisfy $\sup_{x\in\mbb R_+}|f(x)\te{-x}|<\infty$.
Consider the reflected process $Y$ in~\eqref{y} starting at $Y_0=y\in\mbb R_+$. Then $(Z_t, t\ge 0)$,
$Z_t = \te{-q t}f(Y_t) + \int_0^t \te{-qs} \ovl h(Y_s)\td s$, is uniformly integrable (UI) under $\P_y$.
\im[(ii)] Assume $f$ is bounded
and  the reflected process $Y$ in~\eqref{y} starts at $Y_0=y\in\mbb R_+$. Then $(Z_t, t\ge 0)$, with
$Z_t = \te{-q t}f(Y_t) + \int_0^t \te{-qs} \unl h(Y_s)\td s$, is UI under $\P_y$.
\EI
\end{lemma}

\begin{proof}{Proof}
(i) Since by assumption $f(x)\leq C \te{x}$ for all $x\in\R_+$ and some constant $C>0$, it is sufficient to prove that $(\te{-qt+Y_t},t\geq0)$ is UI for $Y_0=y\in\R_+$ and $X_0=0$ in~\eqref{y}. Let $\tau_0:=\inf\{t\geq0:Y_t=0\}$ (with convention $\inf\emptyset=\infty$) and note that $\te{-qt+Y_t}=\I_{\{\tau_0>t\}}\te{-qt+Y_t}+\I_{\{\tau_0\leq t\}}\te{-qt+Y_t}\leq \te{-qt+y-X_t}+\I_{\{\tau_0\leq t\}}\te{-qt+Y_t}$.

First, we analyze the process $(\te{-qt+y-X_t} )$ started at $X_0=0$.  By~\eqref{eq:intS},  $\exists \epsilon>0$ such that $\E[\te{-(1+\epsilon)X_{T_q}}]<\infty$. Hence $\exists p>1$ such that $\psi(-p)<q<qp$, implying $\E[(\te{-qt-X_t})^p]=\te{-(qp-\psi(-p))t}\to0$ as $t\to\infty$. Hence $\sup\{\E[(\te{-qt-X_t})^p]:t\geq0\}<\infty$, making $(\te{-qt+y-X_t},t\geq0)$ UI since $p>1$.
We now prove $(\te{-qt+Y_t},t\geq0)$, started at $Y_0=0$, is UI, which by the strong Markov property implies that $(\I_{\{\tau_0\leq t\}}\te{-qt+Y_t},t\geq0)$ is UI. For any $r\in(0,\infty)$, let $T_r$ be independent of $X$ and exponentially distributed with mean $1/r$. The Wiener-Hopf factorisation for the spectrally negative L\'evy process $X$ in~\cite[Thm~VII.4(i)]{bert96} yields the following identity 
$$
\E [\te{\theta Y_{T_r}} ]= \frac{r}{r-\psi(-\theta)}\cdot\frac{\Phi(r)+\theta}{\Phi(r)}\quad\text{for all $\theta\geq0$ satisfying $\psi(-\theta)<r$.}
$$
Since the function $r\mapsto \frac{1}{r}\E [\te{\theta Y_{T_r}}]=\int_0^\infty \te{-rt}\E[ \te{\theta Y_t}]\td t$ is the Laplace transform of $t\mapsto \E [\te{\theta Y_t}]$
and has a pole of order one at $r=\psi(-\theta)$, by~\cite[Ch.~6]{Widder1941Laplace}, we obtain $
\frac{1}{t}\log \E [\te{\theta Y_t}]\to\psi(-\theta)$ as $t\to\infty$.
By~\eqref{eq:intS},
$\exists p>1$ such that $\psi(-p)<q<qp$. Hence 
$
\E[(\te{-qt+Y_t})^p]=\te{-t(pq-\frac{1}{t}\log \E [\te{p Y_t}])}=\te{-t(pq-\psi(-p))}\to0
$
as $t\to\infty$, implying
 $\sup\{\E[(\te{-qt+Y_t})^p]:t\geq0\}<\infty$.
 Since $p>1$,  the process $(\te{-qt+Y_t},t\geq0)$ is UI.
 
To conclude our analysis, we prove that $\left(\int_0^t \te{-qs} \ovl h(Y_s)\td s,t \geq0\right)$ is UI. Recall $\ovl h(z)=\frac{q}{\ovl R}\te{z}$. The integral $\int_0^t \te{-qs} \ovl h(Y_s)\td s$ is increasing in $t$ and converges a.s. to the limit $L_\infty:=\int_0^\infty \te{-qs} \ovl h(Y_s)\td s$. Observe that this limit satisfies 
$\E[L_\infty]/\ovl R =\E[\te{Y_{T_q}}]<\infty$, since $\psi(-1)<q$. Thus $Z$ is a UI process.

(ii) Since the functions $f$ and $\unl h$ are bounded, so is the process $(Z_t, t\ge 0)$, making it UI.  \halmos 
\end{proof}
\begin{proof}{Proof of Theorem~\ref{thm:ver}.}
(i)  Let an arbitrary $y\in\mbb R_+$ be given.
By an application of a generalised form of 
It\^{o}'s lemma to the process $Z_t = \te{-q t}f(Y_t) + \int_0^t \te{-qs} \ovl h(Y_s)\td s$ 
it follows
$$ Z_t - Z_0 = A_t + M_t - B_t,\q t\ge 0,\quad\text{where}$$
$A_t = \int_0^t \te{-qs}[\Gamma f - qf +\ovl h](Y_{s-})I_{\{Y_{s-}\notin L\}}\td s$, $B_t = \int_{0}^t \te{-qs} f'(Y_{s-})\td X^*_s$
and (denoting $\mbb R_-:=(-\infty,0]$)
$$M_t = -\sigma\int_0^t\te{-qs}f'(Y_s)\td W_s + \int_{[0,t]\times\mbb R_-\setminus\{0\}}\te{-qs}[f(Y_{s-}-x) - f(Y_{s-}) + f'(Y_{s-})x](\pi(\td s\otimes\td x)-\td s\otimes\nu(\td x)).$$
Since $X$ has no positive jumps, $X^*$ is a local time at zero of $Y$~\cite[Thm~VII.1]{bert96}, implying that the closure of the set $\{s\geq0:Y_s=0\}$, which contains $\{s> 0: Y_{s-} = 0\}$, is the support of the measure $\td X^*_s$ on $\R_+$.
Since $f'(0+)=0$ (as $f$ satisfies the HJB~\eqref{HJBI}), we have 
$$
B_t = \int_{0}^t \te{-qs} f'(Y_{s-})\mbf I_{\{s: Y_{s-}=0\}}\td X^*_s = f'(0+) \int_0^t \te{-qs}\mbf I_{\{s: Y_{s-}=0\}}\td X^*_s = 0, \q t\ge 0.
$$
Since $A_t$ is non-negative and $M_t$ is a local martingale (with localising sequence  $T_n\uparrow\infty$ as $n\uparrow\infty$), 
Doob's Optional Stopping Theorem yields 
$0 = \E_y[M_{t\wedge\tau\wedge T_n}]\leq\E_y[Z_{t\wedge\tau\wedge T_n}] - f(y)$ 
for any stopping time $\tau\in\mc T_{\mbf F}$. Letting $n$ and $t$ tend to infinity, 
$Z_{t\wedge\tau\wedge T_n}$ tends to  $Z_{\tau}$ $\P_y$-a.s with $Z_\infty:=\lim_{t\to\infty}Z_t = \int_0^\infty\te{-qt}\ovl h(Y_t)\td t$ 
(the limit holds since  $q>0$, $\ovl h>0$ and $\te{-qt}f(Y_t)\leq \te{-qt+X^*_t-X_t}\to0$ as $t\to\infty$). 
The uniform integrability of 
$Z$ (Lemma~\ref{lem:UIV})  implies that this convergence also holds in $L^1(\P_y)$, so that it holds  $\E_y[Z_\tau]\ge f(y)$. 
As $\tau$ is an arbitrary stopping time, it follows 
\begin{equation}\label{FINEQ}
\ovl F(y) = \inf_{\tau\in\mc T_{\mbf F}}\ovl F_\tau(y) \ge f(y).
\end{equation} 
It is next established that \eqref{FINEQ} remains valid if the inequality is replaced by an equality. Observe that, as $f$ satisfies the HJB~\eqref{HJBI}, it follows $\Gamma f(x) - q f(x) + \ovl h(x)=0$ 
for any $x>0$ in $\mbb R_+\backslash\ovl{\mbb S}^f$. Since $\int_0^t \I_{\{s: Y_{s^-}=0\}}\td s=0$ $\P_y$-a.s.
it follows $A_{t\wedge T^*(f)}$ is zero $\P_y$-a.s. Hence, as $M$ is a local martingale and $Z$ is UI (Lemma~\ref{lem:UIV}), 
$Z_{t\wedge T^*(f)}$ is a UI martingale. Thus, Doob's Optional Stopping Theorem yields $\E_y[Z_{t\wedge T^*(f)}]=f(y)$ for any $t\in\mbb R_+$. Pointwise convergence of $Z_{t\wedge T^*(f)}$ as $t$ tends to infinity  and uniform integrability of $Z$ 
imply then $\E_y[Z_{T^*(f)}]= f(y)$. This identity in conjunction with \eqref{FINEQ} implies $f(y) = \ovl F(y)$, so that the proof of (i) is complete. The proof of (ii) is similar and omitted. \halmos
\end{proof}
\section{Solution of Problem~\eqref{vsm}}\label{sec:sol}
With the verification result in hand we next move to the explicit solution 
of the ``infimum'' optimal stopping problem in \eqref{eq:vi}, restated here for ease of reference:
\begin{equation}\label{oF}
\ovl F(y) = \inf_{\tau\in\mc T_{\mbf F}}\E_y\le[\te{-q\tau}\ovl g(Y_\tau) + \int_0^\tau
\te{-q t}\ovl h(Y_t)\td t\ri],
\end{equation}
where $\ovl g$ and $\ovl h$ are given in \eqref{eq:ghhh}.
In the extreme cases that the drift of $X$ is very large or very small 
it seems natural to expect that immediate exercise or no exercise at all is optimal.
In the intermediate case of a moderate drift one might expect, given the form of the pay-off functions of the problem, 
that it is optimal to stop at the first epoch that the price process has moved a certain distance away from the current maximum. Heuristics from the theory of optimal stopping suggest that the candidate optimal value function can be expected to satisfy a smooth fit principle/continuous fit principle.

Recall that, in order for Problem \eqref{vsm} to be well-posed, we require the integrability conditions in~\eqref{eq:intS}. Under~\ref{As1}-\ref{As3}, the first condition in~\eqref{eq:intS}  can be equivalently expressed as follows: for any $q>0$,
\begin{equation}\label{eq:cond}
	\E[S^*_{T_q}]<\infty \Leftrightarrow 
	\psi(1) < q \Leftrightarrow 1<\Phi(q),
\end{equation} 
where $\Phi$, defined in~\eqref{eq:Inverse_of_psi} above, is the right inverse of the Laplace exponent $\psi$. 
In the following result the optimality of the solution as sketched is confirmed for 
appropriate ranges of the parameters. 
By~\ref{As4}
we have $1\leq 1/ \ovl R<\infty$, while~\eqref{eq:cond} yields $\Phi(q)>\Phi(q)-1>0$ and hence $q>\psi(\Phi(q)-1)>0$ (since $\psi$ is strictly increasing) for all $q>0$.
The solution of~\eqref{oF} is expressed in terms of the constants 
$A^*$ and $B^*$, 
$$A^* := \psi(-1) -q +q/\ovl R \in(-\infty,\infty),\qquad
B^* := \frac{q - \psi(\Phi(q)-1)}{\Phi(q)-1}\in(0,\infty),\quad \text{ for any  $q>\psi(1)$}$$
(by the second condition in~\eqref{eq:intS} we have $\psi(-1)<\infty$), and the function $\ovl U_a: \mbb R_+\to\mbb R$,   $a>0$, defined by
\begin{equation}\label{bU} 
\ovl U_a(z) := \ovl g(z) - \int_0^{(a-z)^+} W^{(q)}(y) \ovl I(z+y)\td y
\end{equation}
\begin{equation}\label{bI} 
\text{with } \quad \ovl I(z) := A^*\te{z}  -  B^*\te{(1-\Phi(q))z},
\end{equation}
where $W^{(q)}$ is the $q$-scale function of $X$ (see~\eqref{def:scale:fn} below). 
Define the candidate optimal selling level
\begin{equation}\label{eq:astar}
a^* := \inf\le\{a\ge 0: \int_{[0,a]} \ovl I(z) W^{(q)}(\td
z)   = 0\ri\},
\end{equation}
with  convention $\inf\emptyset=\infty$. The integral in \eqref{eq:astar} is well-defined (since $W^{(q)}$ is strictly increasing on $(0,\infty)$) and is finite for all $a>0$ since $\ovl I<\infty\iff A^\ast<\infty\iff\psi(-1)<\infty$, which is implied  by~\eqref{eq:intS}.
Finally, for $q\neq \psi(-1)$, we introduce the constant 
$\ovl C:= \frac{q\ovl R^{-1}}{\psi(-1) - q}$ and the function $\ovl k: \mbb R_+\to\mbb R$ given by
\begin{equation}\label{k_function} 
\ovl k(z) := - \ovl C (\te{z} + \te{-\Phi(q) z}/\Phi(q)).
\end{equation}
\begin{theorem}\label{thmI} Let $q> 0$, $\ovl R\in(0,1]$ be given and let Assumptions~\ref{As1}-\ref{As4} and the integrability conditions~\eqref{eq:intS} hold.
Then the optimal stopping problem in~\eqref{oF} admits the following solution:
\begin{itemize}
\item[(i)] if $A^*\ge B^*$ then it is optimal to sell
immediately: $\tau^*\equiv0$ and $\ovl F = \ovl g$;
\item[(ii)] if $A^*\in(0, B^*)$, then $a^*\in(0,\infty)$
and it is optimal to sell the
first moment $S_t$ is smaller or equal to $\exp(-a^*)\,
S^*_t$ (i.e., $Y_t\geq a^\ast$) if this is before $T_q$: $\tau^* = \tau^+_{a^*}:= \inf\{t\ge 0: Y_t\in[a^*,\infty)\}$ and $\ovl F = \ovl U_{a^*}$;
\item[(iii)] if $A^*\leq 0$, then it is optimal to wait
until $T_q$: $\tau^*=\infty$ and $\ovl F= \ovl k$.
\end{itemize}
\end{theorem}
Note that the solution presented in Theorem~\ref{thmI} is complete as the conditions in (i)-(iii) form a partition of the parameter space since, by~\eqref{eq:cond}, assumption~\eqref{eq:intS} implies  $\psi(1)<q$ and hence $0<B^*<\infty$. Furthermore, it is straightforward to verify that the conditions in Theorem~\ref{thmI} agree with those in Theorem~\ref{cor6} 
(in view of the definitions of the Laplace exponent and the infinitesimal generator $\Gamma$). 

In the remainder of the section the assumptions of Theorem~\ref{thmI} are assumed to hold. In particular, by~\eqref{eq:intS}, the inequalities $\Phi(q)>1$ and $\psi(-1)<\infty$ are satisfied.
The proof of Theorem~\ref{thmI} rests on a number of properties of the value-functions of the three 
candidate optimal strategies given in the following auxiliary Lemmas~\ref{lem:g},~\ref{lem:gko} and~\ref{lem:U}.

\begin{lemma}[The function $\ovl g$]\label{lem:g} The following statements hold.  
\BI
\im[(i)] The function $\ovl g$ in~\eqref{eq:ghhh}  is in $C^2(\mbb R_+)$ and satisfies $\ovl g(y)= \E[\te{y} \vee \te{X^*_{T_q}-X_0}]$,  $y\in\mbb R_+$, and
 $\ovl g'(0+)=0$.

\im[(ii)] $\Gamma \ovl g(z) - q \ovl g(z) + \ovl h(z)=\ovl I(z)$ for $\ovl I$ in \eqref{bI}.

\im[(iii)] If $A^*\ge B^*$, then $\ovl I(z)\geq 0$ for all $z\in\mbb R_+$.
\EI
\end{lemma}

\begin{proof}{Proof}
(i,ii) The properties of $\ovl g$ directly follow from its form in \eqref{eq:ghhh}, and 
positivity of $B^*$ follows from the monotonicity of $\psi$.

(iii) If $A^*\ge B^*$ then  $\ovl I(0)\ge 0$. 
Furthermore, $B^*>0$  since $q=\psi(\Phi(q))$, $s\mapsto \Phi(q)$ is strictly increasing, and, by assumption, $\Phi(q)>1$. Hence $z\mapsto \ovl I(z)$ is strictly increasing, implying
$\ovl I>0$ on $(0,\infty)$. \halmos
\end{proof}

\begin{lemma}[The function $\ovl k$]\label{lem:gko}  The function $\ovl k$ defined in \eqref{k_function} satisfies the following.
\BI
\im[(i)] 
$\ovl k$ is in $C^2(\mbb R_+)$ and satisfies the equation $\Gamma \ovl k - q \ovl k + \ovl h = 0$ with $\ovl k'(0+)=0$.
\im[(ii)] $\ovl k$ admits the representation $
\ovl k(z) = \E_z\le[\int_0^\infty \te{-qt}\ovl h(Y_t)\td t\ri]$.
\im[(iii)] If $A^*\leq 0$,  it holds $\ovl k\leq \ovl g$.
\EI
\end{lemma} 
\begin{proof}{Proof}
(i, ii) Smoothness properties of $\ovl k$ follow directly from its form, while
the stochastic representation of $\ovl k$ follows by an application of Ito's lemma 
and Lemma~\ref{lem:UIV}(i) above
to $\te{-qt}\ovl k(Y_t)$. 

(iii) Recall $\ovl k(y)-\ovl g(y)
= a\te{y} + b \te{(1-\Phi(q)) y} + c \te{-\Phi(q) y}$,
where $a = -(\ovl C+1)$, $ b = -(\Phi(q)-1)^{-1}$, $c = - \ovl C
/\Phi(q)$.
Straightforward manipulations show that $A^*\leq 0$ implies 
$\ovl C+1\ge 0$. In particular, with
$\ovl D := \frac{\Phi(q)^2}{\Phi(q)^2 - 1} > 1$ it holds $\ovl C+\ovl D>0$.
Thus, since $a$ and $b$ are non-positive, it follows that 
the function $(\ovl k(y)-\ovl g(y))\te{\Phi(q) y}$
is non-increasing which combined with the identity 
$\ovl k(0) - \ovl g(0) = a+b+c = -(1+1/\Phi(q))[\ovl C + \ovl D] < 0$ 
implies that $\ovl k(y)<\ovl g(y)$ for all $y\in\mbb R_+$. \halmos
\end{proof}
\begin{lemma}[The function $\ovl U_{a^*}$]\label{lem:U}
\BI
\im[(i)] For any $a>0$ it holds 
\begin{equation}\label{eq:Ua0}
\ovl U_a'(0+) = \int_{[0,a]} \ovl I(z) W^{(q)}(\td
z).
\end{equation}
\im[(ii)]  If $0<A^* < B^*$, then $a*$ defined in~\eqref{eq:astar} satisfies $a^*\in(0,\infty)$.
\im[(iii)] Let $A^* \in(0, B^*)$. The function $\ovl U_{a^*}$ is $C^2(\mbb R_+\backslash\{a^*\})\cap C^1(\mbb R_+)$ 
[if $X$ has unbounded variation] and $C^1(\mbb R_+\backslash\{a^*\})\cap C^0(\mbb R_+)$ 
[if $X$ has bounded variation] and
satisfies the system 
\begin{align}
\label{GU} &\Gamma \ovl U_{a^*}(z) -
q \ovl U_{a^*}(z) + \ovl h(z)=0\q\text{ for $z\in(0,a^*)$}, \\
\label{bc1} &\ovl U_{a^*}'(0+)=0, \q \ovl U_{a^*}(a^*) = \ovl g(a^*),\\
\label{bc2} &\ovl U_{a^*}'(a^*-) = \ovl g'(a^*+)
\end{align}
where the boundary condition \eqref{bc2} holds only if $X$ has paths of unbounded variation and~\eqref{GU} holds in distributional sense.
Denoting $\tau^+_a := \inf\{t\ge 0: Y_t\in[a,\infty)\}$, $a\ge 0$, the function $\ovl U_{a^*}$ 
equals
$$\ovl U_{a^*}(y)=\E_y\le[\te{-q\tau^+_{a^*}}\ovl g(Y_{\tau^+_{a^*}}) + \int_0^{\tau^+_{a^*}}\te{-qt}\ovl h(Y_t)\td t\ri].$$
\im[(iv)] Suppose 
$A^*\in(0,B^*)$.
Then  $\ovl U_{a^*} < \ovl g$ on $[0,a^*)$ and $\ovl I(z)>0$ for $z\ge a^*$. 
\EI
\end{lemma}
\begin{proof}{Proof}
(i) By a change of variables and application of Fubini's 
theorem it follows that, for any $a>0$, 
$$
\ovl U_a(z) = \ovl g(z) - \int_{[0,a-z]} \int_{u+z}^a \ovl I(y)\td y \,W^{(q)}(\td u), 
\qquad \text{for any $z\in(0,a)$}.
$$
Differentiation with respect to $z$ yields for $z\in[0,a]$,
\begin{equation}\label{eq:Up}
\ovl U_a'(z)=\ovl g'(z) + \int_{[0,a-z]} \ovl I(u+z) W^{(q)}(\td u), 
\end{equation}
which results in the stated expression (as $\ovl g'(0+)=0$).

(ii) Since $\ovl I(0) = A^* - B^* <0$, it holds $\ovl U_a'(0+)<0$ for all 
$a$ sufficiently small, in view of Eqn.~\eqref{eq:Ua0}. 
Furthermore, since 
$\ovl I(z)=A^*\te{z}  -  B^*\te{(1-\Phi(q))z}$ and $\Phi(q)>1$, it follows $\ovl U'_a(0+)\uparrow
\infty$ as $a\uparrow\infty$ and $\ovl I$ is strictly positive after its first zero. Since $a\mapsto \ovl U_a'(0+)$ is continuous,
the intermediate value theorem thus implies that there exists
$a^*\in(0,\infty)$, such that $\ovl U'_{a^*}(0+)=0$. Moreover, $a^*$ is unique and given by~\eqref{eq:astar}.

(iii) From \eqref{eq:Up} it follows that $\ovl U_a'$ is continuous on $[0,a]$, 
and is in addition $C^1$ on $[0,a)$ if $X$ has unbounded variation. As mentioned before, if $X$ has unbounded variation, then 
$W^{(q)}$ is  $C^1$ on $(0,\infty)$ and $W^{(q)}(0)=0$).
The fact that $\ovl U_{a^*}$ satisfies the boundary conditions \eqref{bc1} follows directly 
from the form of $\ovl U_a$ and the definition of $a^*$, while the validity of 
\eqref{bc2} follows from the fact that $W^{(q)}(0)=0$ when $X$ has unbounded variation.
 
 Define the function $\ell:(-\infty,a^*]\to\mbb R$ by 
$\ell(z)=\ovl U_{a^*}(a^*-z) - \ovl g(a^*-z)$ for any $z\leq a^*$,
where $\ovl g(y)$ and  $\ovl U_{a^*}(y)$ for  $y\leq 0$ are defined by 
the formulas in \eqref{eq:ghhh} and \eqref{bU}. Verifying that $\ovl U_{a^*}$ satisfies 
\eqref{GU} (in distributional sense) 
is equivalent to showing that $\ell$ satisfies 
the equation
\begin{equation}\label{eqel}
 \Gamma \ell(z) -
q \ell(z) = - \ovl I(a^*-z), \qquad z>0,
\end{equation}
in the sense of distributions, where $\ovl I(y)$ is defined by \eqref{bI} for $y<0$. 
Since (from the definition of $\ovl U_{a^*}$)
$$
\ell(x) = - \int_0^x W^{(q)}(y) \ovl I(a^*+y-x)\td y,
$$
it follows from the form of $\mc LW^{(q)}$ in~\eqref{def:scale:fn} that the Laplace transform $\mc L\ell$ is given by
\[
(\mc L\ell)(\theta) = - \frac{1}{\psi(\theta)-q}(\mc L \WT I)(\theta), \q\theta > \Phi(q).
\]
Hence
\begin{equation}\label{eq:LPid}
\mc L\ell(\theta)[\psi(\theta)-q] = - (\mc L \WT I)(\theta),
\end{equation}
where $\WT I:\mbb R_+\to\mbb R$ is the map given by $\WT I(z) = I(a^*-z)$ for $z\in\mbb R_+$.
Laplace inversion of \eqref{eq:LPid} and the continuity of $\ovl I$ and  $\Gamma \ell(z) -
q \ell(z)$ on $\mbb R_+$ imply that \eqref{eqel} holds true.

(iv) Since $z\mapsto \ovl I(z)$ is strictly increasing,
it follows that there exists a unique $\beta$ satisfying $\ovl I(\b)=0$ and 
\begin{equation}\label{beta}
\ovl I(z)<0 \text{ for $z<\beta$,}\quad\ovl I(z)>0  \text{ for $z>\b$.}
\end{equation}
Furthermore, in view of the form \eqref{eq:Ua0} of $\ovl U'_{a}(0+)$ 
and the definition of $a^*$, it follows that we have $a^*>\beta$, 
and $\int_z^{a^*} W^{(q)}(y-z)\ovl I(y)\td y$ is strictly positive for
all $z\in[\b,a^*)$. The latter fact implies that $\ovl U_{a^*}(z) < \ovl g(z)$ for
$z\in[\b,a^*)$, in view of the definition of $\ovl U_{a^*}$. 
To complete the proof of the assertion we verify next that 
$\ovl U_{a^*}(z)$ is strictly smaller than $\ovl g(z)$, 
also for all $z\in[0,\beta)$. An application of Ito's lemma 
in conjunction with Lemma~\ref{lem:U} and the fact that $\ovl I(z)<0$ 
on $[0,\beta)$ show that 
the process 
$\te{-q(t\wedge\tau^+_\beta)}(\ovl U_{a^*}-\ovl g)(Y_{t\wedge\tau^+_\beta})$ 
is a strict sub-martingale with $\ovl U_{a^*}(x) - \ovl g(x)\leq 0$ 
for all $x\ge\beta$. Hence, for any $x\in[0,\beta)$, 
$\ovl U_{a^*}(x)-\ovl g(x)< \E[\te{-q\tau^+_\beta}(\ovl U_{a^*}-\ovl g)(Y_{\tau^+_\beta})]
\leq 0$. This completes the proof of the inequality 
$\ovl U<\ovl g$ on $[0,a^*)$. \halmos
\end{proof}
\begin{proof}{Proof of Theorem~\ref{thmI}}
The assertions in the theorem follow from Theorem~\ref{thm:ver}
once it has been shown that the candidate value functions each solve the HJB equation~\eqref{HJBI}.
The remainder of the proof consists in showing that this is indeed the case. \\
(i) Lemma~\ref{lem:g} implies that $\ovl g$ satisfies the HJB equation. \\
(ii) From Lemma~\ref{lem:U}(iii, iv) it follows that $\ovl U_{a^*}$ solves HJB equation ~\eqref{HJBI}. 
Furthermore, since the set $\{z\in\mbb R_+: \ovl U_{a^*}(z)=\ovl g(z)\}$ equals  $[a^*,\infty)$, Theorem~\ref{thm:ver}(i) implies $\tau^*=\tau^+_{a^*}$.\\
(iii) In view of Lemma~\ref{lem:gko} it follows that $\ovl k$ satisfies the HJB equation ~\eqref{HJBI} 
in this case, and $\tau^*=\infty$. \halmos
\end{proof}

\section{Solution of Problem~\eqref{vsma}}\label{sec:supop}
We turn next to the formulation of the problem~\eqref{vsma} in terms of the reflected L\'{e}vy process $Y$:
\begin{equation}\label{eq:ovlF}
\unl F(y) = \sup_{\tau\in\mc T_{\mbf F}}\E_y\le[\te{-\gamma\tau}\unl g(Y_\tau) + \int_0^\tau
\te{-\gamma t}\unl h(Y_t)\td t\ri], 
\end{equation}
where $\gamma = q + \a$, and the exponential factors $\exp\{-\a\tau\}, \exp\{-\a T\}$, 
for some nonnegative constant $\a$, represent the impatience of the owner of the stock.
Note that $\unl F(y)$ is bounded by 1. Throughout this section we consider that Assumptions~\ref{As1}-\ref{As4} hold, and that the jump measure of $X$ admits a completely monotone density.

As in the infimum problem the strategies of immediately stopping and waiting forever  
are expected to be optimal when the drift is small or large respectively. 
In the intermediate case of moderately sized drift, the candidate solution stops as soon as the process comes {\em sufficiently close} to its running maximum. 
In particular, in the case $Y_0=0$ (i.e., when the initial values of the running maximum and the process are equal) it is optimal to stop immediately.
In the next result the optimality of the described strategies is established and an explicit partition 
of the parameters space is identified into sections where each of the discussed strategies is optimal. 
This partition is expressed in terms 
of the constant
\begin{equation}\label{eqn.A_star}
 A_* = \psi(1) - \gamma + \unl Rq,
\end{equation}
and the quantities
$m(\a,q) = \E\le[\te{-\a T_q} S_{T_q}/S^*_{T_q}\ri]$ \&  $M(q) = \E\le[1/S^*_{T_q}\ri]$ for any $\alpha \geq 0$ and $q>0$.
 These expectations are explicit in terms of the Laplace exponent $\psi$ and its inverse $s\mapsto\Phi(s)$. Indeed,  since the
Laplace transforms of $ X^\ast_{T_q} := \sup_{0\leq s\leq T_q}X_s-X_0$ and $X_{T_q}-X_0-X^\ast_{T_q}$  are given by
$$%
 \E\left[\exp\{s X^\ast_{T_q}\}\right] = \frac{\Phi(q)}{\Phi(q) - s}\quad\&\quad 
\E\left[\exp\{s (X_{T_q}-X_0-X^\ast_{T_q})\}\right] = \frac{q}{q - \psi(s)} \frac{\Phi(q) - s}{\Phi(q)},\quad s < \Phi(q), 
$$
cf,~\cite[Cor VII.2]{bert96}, we obtain the following expressions for $M(q)$ and $m(\alpha,q)$:
$$ M(q)=\frac{\Phi(q)}{\Phi(q) + 1}\quad\&\quad  m(\a,q) =\begin{cases} \unl R 
\frac{q}{\gamma - \psi(1)}\frac{\Phi(\gamma)-1}{\Phi(\gamma)}, &  \gamma \neq \psi(1),\\
	\unl R q\Phi'(\psi(1)), & \gamma = \psi(1).
	\end{cases}
    $$
Set $\unl C := \frac{q\unl R}{\psi(1) - \gamma}$ (when $\gamma\neq \psi(1)$) and introduce an auxiliary function $ \unl k:\mbb R_+\to\mbb R$ as follows: $$\text{$\unl k(z) :=  
- \unl C (\te{-z} - \te{-\Phi(\gamma) z}/\Phi(\gamma))$ if $\gamma \neq \psi(1)$ and $\unl k(z) :=  q\unl R \Phi'(\psi(1)) \te{-z}(1+z)$ if $\gamma = \psi(1)$.}$$
 For any $b> 0$, and if $\gamma \neq \psi(1)$, then we define the function $ \unl V_b:\mbb R_+\to\mbb R$ as
\begin{equation}\label{uVb}
    \unl V_{b}(z) =\le[\unl C\te{-b} + \unl g(b)\ri]\te{-\Phi(\gamma)(z-b)} - \unl C \te{-z}.
\end{equation}
If $\gamma = \psi(1)$, then set $\unl V_{b}(z) = \te{-z}[\unl g(b)\te{b} + q\unl R \Phi'(\gamma)(z-b)].$
Define the candidate optimal level by 
\begin{equation}
\label{eq:b_star}
b_* := - \frac{1}{\Phi(q)}\log\le(H_\gamma\frac{q\unl R + \psi(1) - \gamma}{\Phi(q) + 1 - \Phi(\gamma)}\ri),
\end{equation}
\[
\text{where}\quad H_\gamma := \begin{cases} (\Phi(q) + 1)\frac{1-\Phi(\gamma)}{\psi(1)-\gamma}, &  \gamma \neq \psi(1),\\
(\Phi(q) + 1)\Phi'(\psi(1)), &  \gamma = \psi(1).
\end{cases}
\]
The solution of the optimal stopping problem in~\eqref{eq:ovlF} is given in the next theorem.

\begin{theorem}\label{thm:22} Let $q>0$, $\a\ge 0$, $\unl R\in(0,1]$ be given 
and assume that $X$ is a spectrally
negative L\'{e}vy process. Then the optimal
stopping problem admits the following solution:
\begin{itemize}
\item[(i)] If $A_* \leq 0$  then it is optimal to sell
immediately: $\tau^*=0$ and $V^* = \unl g$.

\item[(ii)] If $A_*>0$ and $m(\a,q)< M(q)$, 
then $b_*\in(0,\infty)$ and it is optimal to sell at the first moment 
that $S_t$ is larger than $\exp(-b_*)\, S^*_t$ if this occurs before $T_q$:
$\tau^* = \tau^-_{b_*}$, $V^* = \unl g$ on $[0,b_*]$ and $V^*=\unl V_{b_*}$ on $(b_*,\infty)$ (see Lemma~\ref{lem:V2} for definition of $\tau^-_{b_*}$).

\item[(iii)] If $A_*> 0, \text{ and } m(\a,q)\ge M(q)$,
then it is optimal to wait
until default, i.e., $\tau^*=\infty$ and $V^*=\unl k$.
\end{itemize}
\end{theorem}

Theorem~\ref{cor7} follows as direct consequence of
Theorem~\ref{thm:22}. Indeed, setting $\alpha = 0$, observe that the condition $A_*\leq 0$ is equivalent to
$-\unl C S_0 = \E[S_{T_q}] \leq S_0.$ The proof of Theorem~\ref{thm:22} rests on the following lemmas, 
giving the key-properties of the value functions of the three candidate optimal strategies.
\begin{lemma}[The functions $\unl g$ and $\unl k$]\label{lem:gk2} Let $q>0$ and $\alpha\ge 0$ and recall  $\unl h$ in~\eqref{eq:ghhh2}.
\BI
\im[(i)] For any $y\in\mbb R_+$, $\unl g(y) = \E[\te{-(y\vee X^*_{T_q-})}]$ and 
it holds $\unl g\in C^2(\mbb R_+)$ with $\unl g'(0+)=0$. Moreover, for any $z\in\mbb R_+$, we have 
$\unl I(z) = \Gamma \unl g(z) - \gamma \unl g(z) + \unl h(z)$, where $\unl I(z):=A_* \te{-z}-B_* \te{-(1+\Phi(q))z}$ and $B_*:=\frac{\psi(1+\Phi(q))-\gamma}{1+\Phi(q)}$. Moreover, if $A_* \leq 0$,
then $\unl I(z)\leq 0$ for all $z\in\mbb R_+$.

\im[(ii)]  The function $\unl k$ is $C^2(\mbb R_+)$  with $\unl k'(0+)=0$ 
and satisfies the equation 
$\Gamma \unl k(x) - \gamma \unl k(x) + \unl h(x) = 0$ for any $x>0$.
Furthermore, $\unl k$ admits the representation $
\unl k(z) = \E_z\le[\int_0^\infty \te{-\gamma t}\unl h(Y_t)\td t\ri]$.
\im[(iii)] If $ A_*> 0$ and $m(\a,q)\ge M(q)$, it holds
$\unl k(z) > \unl g(z)$ for all $z>0$.
\EI
\end{lemma}
\begin{proof}{Proof}
(i) Since (by~\ref{As2}) $X$ is spectrally negative with non-monotone paths, the law of $X^*_{T_q-}=X^*_{T_q}$ is exponential with parameter $\Phi(q)$ (by a classical argument using the  martingale $\exp(\Phi(q)X_t-qt)$ and the absence of positive jumps).  
Hence $\E[\te{-(y\vee X^*_{T_q-})}]=\te{-y}\int_0^y\Phi(q)\te{-\Phi(q)r} \td r + \int_y^{\infty} \Phi(q)\te{-(1+\Phi(q))r}\td r= \unl g(y)$ by definition~\eqref{eq:ghhh2}.
It is easy to see $\unl g \in C^2(\mbb R_+)$ and satisfies $\unl g'(0+)=0$. The representation $\unl I(z) = \Gamma \unl g(z) - \gamma \unl g(z) + \unl h(z)$ follows from the fact that $\Gamma \te{-Ky} = \psi(K)\te{-Ky}$ for $K \geq 0$. Finally, observe that when $A_\ast \leq 0$, then  $\gamma\geq \psi(1) + \unl Rq$ and hence  $B_\ast -A_\ast\geq \frac{\psi(1+\Phi(q))-\psi(1)-\unl Rq}{1+\Phi(q)}\geq \frac{\psi(\Phi(q))-\psi(0)-\unl Rq}{1+\Phi(q)}=\frac{(1-\unl R)q}{1+\Phi(q)}\geq0$. Thus $\unl I(0) = A_\ast-B_\ast \leq 0$. Since $z \mapsto A_\ast - B_\ast \te{-\Phi(q)z} $ is monotone and $A_\ast - B_\ast \te{-\Phi(q)z}\uparrow A_\ast\leq0$ as $z\to\infty$, the function 
$\unl I (z) = \te{-z}(A_\ast - B_\ast \te{-\Phi(q)z})$ is non-positive for all $z\in(0,\infty)$.\\
(ii) If $\psi(1) \neq \gamma$, identity  $\Gamma \unl k(x) - \gamma \unl k(x) + \unl h(x) = 0$ holds for any $x>0$ by definition of $\unl k$ above and the fact  $\Gamma \te{-Ky} = \psi(K)\te{-Ky}$ for $K \geq 0$. If $\psi(1) = \gamma$, note that $\Gamma (\te{-z}(1+z)) = \psi(1)\te{-z}(1+z) - \psi'(1)\te{-z}$. It is straightforward to verify $\Gamma \unl k(x) - \gamma \unl k(x) + \unl h(x) = 0$ by recalling $\Phi'(\psi(1)) = \frac{1}{\psi'(1)}$. The stochastic representation of $\unl k$ now follows by an application of Ito's formula to $\te{-\gamma t}\unl k(Y_t)$.\\
(iii) Assume first $\psi(1)\neq\gamma$. Then $\unl k(z) - \unl g(z) = a\te{-z} + 
b \te{-(1+\Phi(q))z} +c
\te{-\Phi(\gamma) z},$ 
where 
$a=-(\unl C+1)$, $b=(\Phi(q)+1)^{-1}$ and $c= \unl C\Phi(\gamma)^{-1}$
with $\unl C = \frac{q\unl R}{\psi(1) - \gamma}$.
Note that $\unl k(0)-\unl g(0) = m(\a,q)-M(q)\ge 0$. It follows that the function $l(z):=\te{z}(\unl k(z)-\unl g(z))$ satisfies $l(0)=\unl k(0)-\unl g(0)\ge0$, 
$l'(0+)=  m(\a,q) - M(q) \ge 0$, $l(\infty):=\lim_{x\to\infty}l(x) =+\infty$ if $\psi(1) > \gamma$ and $l(\infty)=a$ if $ \psi(1) < \gamma$.
Since $l(z)-a$ is a linear combination of two exponentials, 
it is straightforward to verify that $l(z) = \te{z}(\unl k(z)-\unl g(z))>0$ for all $z>0$. 

Assume now $\psi(1)=\gamma$. Then $\unl k(0) - \unl g(0) = q \unl R \Phi'(\psi(1)) - \frac{\Phi(q)}{1+\Phi(q)} = m(\alpha,q) - M(q) \geq 0$. It follows that the function $l(z):= \te{z}(\unl k(z) - \unl g(z))$ satisfies $l(0) = \unl k(0) - \unl g(0) \geq 0$ and $l'(0+) = m(\alpha,q) - M(q) \geq 0$. Since $l'(z) = q \unl R \Phi'(\psi(1)) - \frac{\Phi(q) \te{-\Phi(q)z} }{1+\Phi(q)}$ is increasing, for $z>0$ we have $l(z)> 0$  and $\unl k(z) - \unl g(z) > 0$.\halmos
\end{proof}

\begin{lemma}[The function $\unl V_{b_*}$]\label{lem:V2}  Assume $A_*>0$ and $m(\a,q)< M(q)$.  For any $b>0$, let  $\WT V_b:\mbb R_+\to\mbb R$ be equal to 
$\unl g$ (defined in~\eqref{eq:ghhh2}) on $[0,b)$ and  to $\unl V_{b}$ (defined in~\eqref{uVb}) on  $[b,\infty)$.
\BI
\im[(i)] 
There exists a unique $b_*\in(0,\infty)$ (given in~\eqref{eq:b_star}) such that   $\WT V_{b_*} > \unl g$ on $( b_*,\infty)$ and the smooth fit  $\unl V_{b_*}'(b_*)=\unl g'(b_*)$ holds (note that the right derivative of $\WT V_{b_*}$ at $b_\ast$ equals $\unl V_{b_*}'(b_*)$).
\im[(ii)] The function $\WT V_{b_*}$ is $C^2(\mbb R_+\backslash\{b_*\})\cap C^1(\mbb R_+)$
and satisfies the system
\begin{equation}\label{eq:viv}
\begin{cases}
\Gamma \WT V_{b_*}(z) - \gamma \WT V_{b_*}(z) + \unl h(z) = 0 & z> b_*\\
\Gamma \WT V_{b_*}(z) - \gamma \WT V_{b_*}(z) + \unl h(z) < 0 & z\in[0,b_*).
\end{cases}
\end{equation}
\im[(iii)] For any $b>0$, define  $\tau^-_{b} = \inf\{t\ge0: Y_t \in [0,b]\}$. Then
the following representation holds:
$$
\WT V_{b_*}(z) = \E_z\le[\te{-\gamma{\tau^-_{b_*}}}\unl g(Y_{\tau^-_{b_*}}) + \int_0^{{\tau^-_{b_*}}}\te{-\gamma t}\unl h(Y_t)\td t \ri], \q z\in\mbb R_+.
$$
\EI
\end{lemma}
\begin{proof}{Proof}
(i) Assume first $\psi(1)\neq\gamma$. For any $z\geq0$,  the equation $\frac{\td}{\td b}\unl V_{b}(z)=0$ in $b>0$ is satisfied if and only if $f(b)=0$, where $f(b):=(\unl C+1)(\Phi(\gamma)-1) + (1-\frac{\Phi(\gamma)}{\Phi(q)+1})\te{-\Phi(q) b}$ (substitute definition~\eqref{eq:ghhh2} of $\unl g$ into~\eqref{uVb} and differentiate). Since $f$ is monotone, $f(b)\to(\unl C+1)(\Phi(\gamma)-1) = \frac{\Phi(\gamma)-1}{\psi(1)-\gamma}A_*< 0$ as $b\to\infty$ and $f(0)= (\unl C+1)(\Phi(\gamma)-1) + (1-\frac{\Phi(\gamma)}{\Phi(q)+1}) = -\Phi(\gamma)(m(\a,q) - M(q))>0$, $\exists ! b_\ast>0$, given in~\eqref{eq:b_star}, such that $f(b_\ast)=0$. 
The case $\psi(1) =\gamma$ is analogous:  the function $f(b) := \frac{\Phi(q)}{1+\Phi(q)}\te{-\Phi(q) b} - q \unl R \Phi'(\psi(1))$ has a unique root since  $f(0) = M(q)-m(\alpha,q) > 0$ and $f(b) \to -m(\alpha,q) <0$ as $b\to\infty$. 
 
Fix arbitrary $z\neq b_\ast$. Note that $f(b)$ in the proof of part~(i) has the same sign as the derivative $\frac{\td}{\td b}\unl V_{b}(z)$ for all $b>0$. Since $f(b)>0$ (resp. $f(b)<0$) for $b\in(0,b_\ast)$ (resp. $b\in(b_\ast,\infty)$), the function $b\mapsto \unl V_{b}(z)$ has a maximum at $b=b_\ast$.
Thus we obtain $\unl V_{b_\ast}(z)> \unl V_{z}(z)= \unl g(z)$,  implying $\WT V_{b_*} > \unl g$ on $( b_*,\infty)$.
By the definition of $\unl V_{b_\ast}$ in~\eqref{uVb}, the smooth fit condition $\unl V_{b_*}'(b_*)=\unl g'(b_*)$
reduces to the identity $f(b_\ast)=0$, where $f$ as given in the previous paragraph, concluding the proof of part~(i).

(ii) Using $\Gamma \te{-Kz} = \psi(K)\te{-Kz}$ for $K,z \geq 0$ and the definition of $\unl h$ in~\eqref{eq:ghhh2}, the equality in~\eqref{eq:viv} follows directly from 
the form the definition of $\WT V_{b_\ast}=\unl V_{b_*}$ on $(b_\ast,\infty)$.
To establish the inequality in~\eqref{eq:viv},
observe 
that, since $g(z)=\WT V_{b_\ast}(z)$ for $z\in[0,b_\ast)$, we have $\Gamma \WT V_{b_\ast}(z)=\Gamma \unl g(z) + \unl J(z)$, where 
\begin{equation*}
\unl J(z) := \int_{[b_*-z,\infty)}[\unl V_{b_*}(z+y)-\unl g(z+y)]\WH\nu(\td y).
\end{equation*}
Recall $\unl I = \Gamma \unl g - \gamma \unl g + \unl h$. Hence 
$\Gamma \WT V_{b_\ast} - \gamma \WT V_{b_\ast} + \unl h
= \unl I +  \unl J$ on  $[0,b_*)$.
Hence
$I(b_*)+J(b_*-):=\lim_{z\uparrow b_*}(I(z)+J(z))
=
\frac{\sigma^2}{2}\unl g''(b_*)-(\mu+\kappa)\unl g'(b_*)+
\int_{(0,\infty)}
(V_{b_*}(b_*+y)
-\unl g(b_*)
-y\unl g'(b_*)\mathbf{I}_{\{0<y\leq 1\}}
)\WH\nu(\td y)  
-\gamma\unl g(b_*)+\unl h(b_*)
$.
Substituting the smooth fit from part~(i) we obtain 
$I(b_*)+J(b_*-)=\Gamma \WT V_{b_\ast}(b_\ast+) - \gamma \WT V_{b_\ast}(b_\ast) + \unl h(b_\ast)+\frac{\sigma^2}{2}(\unl g''(b_*)-\WT V_{b_\ast}''(b_\ast+))$.
Since $\Gamma \WT V_{b_*}(z) - \gamma \WT V_{b_*}(z) + \unl h(z) = 0$ for $z>b_\ast$, we get 
$$I(b_*)+J(b_*-)=\frac{\sigma^2}{2}(\unl g''(b_*)-\WT V_{b_\ast}''(b_\ast+))=\frac{\sigma^2}{2}e^{-b_*}\Phi(q)
\frac{\Phi(\gamma)-1}{\psi(1)-\gamma}A_*\leq0.$$

The HJB equation requires proving  that $\unl I+\unl J<0$ on $[0,b_\ast)$. Below we prove that $\unl I(b_\ast)<0$ and that $\unl I$ is increasing on $[0,b_\ast)$.
 
In order to prove $\unl I$ is strictly increasing and $\unl I(b_\ast)<0$, we first show $\unl I<0$ on $[0,b_\ast]$.

To see this inequality holds in the case $\gamma\neq\psi(1)$,
note first that in view of the definitions of $b_*, A_*, B_*$ we have
$$	\te{b_*} \unl I(b_*) = A_* - B_* \te{-\Phi(q) b_*}= A_*\le(1 - \frac{(\psi(\Phi(q) +1) - \gamma)(1 - \Phi(\gamma))}{(\psi(1)-\gamma)(1-\Phi(\gamma) + \Phi(q))}\ri).$$
Note that $B_\ast>0$ if and only if $\psi(\Phi(q)+1)>\gamma$, which is equivalent to $\Phi(q)+1>\Phi(\gamma)$. Since $0<f(0)-\lim_{b\to\infty} f(b)=1-\frac{\Phi(\gamma)}{\Phi(q)+1}$ in the proof of part~(i), we conclude $\Phi(q)+1>\Phi(\gamma)$ and hence $B_\ast>0$.
Since  $A_*>0$ and 
$
\frac{\psi(\Phi(q)+1) - \gamma}{-\Phi(\gamma) + \Phi(q)+1} = \frac{\psi(\Phi(q)+1) - \psi(\Phi(\gamma))}{\Phi(q)+1-\Phi(\gamma)}  > \frac{\psi(1)-\gamma}{1 - \Phi(\gamma)} >0
$ (by strict convexity of $\psi$ and assumption $\gamma\neq\psi(1)$), we conclude $\te{b_*} \unl I(b_*)<0$.

The inequality $\unl I(z)<0$ for $z\in[0,b_\ast]$ thus follows 
since $\te{z}\unl I(z) = A_* - B_* \te{-\Phi(q) z}\leq \te{b_*}\unl I(b_*)<0$.
Hence,
$\unl I'(z) = -\te{-z}[A_* - (1 + \Phi(q)) B_* \te{-\Phi(q) z}] = 
-\te{-z}[I(z)\te{z} - \Phi(q) B_*\te{-\Phi(q) z}]>0$ for any $z\in[0,b_*]$, implying
$\unl I$ is strictly  increasing on $[0,b_*]$. A similar argument implies that $\unl I$ is strictly increasing on $[0,b_\ast]$ in the case $\gamma=\psi(1)$.\\
Finally, we prove that $\unl J$ is increasing on $[0,b_{\ast}]$. Since the L\'evy measure of $X$ is completely monotone, then the L\'evy measure of $Y$ has a density which is \textit{absolutely monotone}, denoted by $\WH{\pi}$. We can write
\begin{align*}
	\unl J(z) &= \int_{[b_*-z,\infty)}[\unl V_{b_*}(z+y)-\unl g(z+y)]\WH\nu(\td y) \\
	&= \int_{[b_*-z,\infty)}[\unl V_{b_*}(z+y)-\unl g(z+y)]\WH{\pi}(y)\td y\\
	&= \int_{[b_*,\infty)}[\unl V_{b_*}(y)-\unl g(y)]\WH{\pi}(y - z)\td y.
\end{align*}
 It now follows that 
 	$\unl J'(z) = - \int_{[b_*,\infty)}[\unl V_{b_*}(y)-\unl g(y)]\WH{\pi}'(y - z)\td y \geq 0$,
 where the inequality follows from the fact that $\WH{\pi}$ is absolutely monotonous and $\unl V'_{b_*}(z)-\unl g'(z) > 0$
 for all $z>b_*$ and $\unl V'_{b_*}(b_*)-\unl g'(b_*)=0$.\\
 (iii) The stochastic representation follows from and application of Ito's lemma in conjunction with the variational inequality~\eqref{eq:viv}.
\halmos
\end{proof}

The properties of the candidate value functions  imply 
Theorem~\ref{thm:22} via a verification argument.

\begin{proof}{Proof of Theorem~\ref{thm:22}}
The statements in the theorem follow from Theorem~\ref{thm:ver} (ii) once it has been shown that the candidate value functions each solve the HJB equation~\eqref{HJBII}. Lemmas~\ref{lem:gk2}(i-ii), \ref{lem:V2} and Lemma~\ref{lem:gk2}(iii)
imply that the functions $\unl g$, $\WT V_{b_*}$ and $\unl k$ solve 
the HJB equation~\eqref{HJBII} in cases (i) -- (iii), respectively. 
The forms of optimal stopping times in these different cases follow by noting that the functions
$\unl g$, $\WT V_{b_*}$ are equal to 
$\unl g$ on the sets $\mbb R_+$, $[0,b_*]$, respectively,
and $\unl k(z)=\unl g(z)$ only possibly for $z=0$. \halmos
\end{proof}


\appendix
\section{Scale functions}\label{app:Scale_Fun}
The $q$-\textit{scale function} $W^{(q)}$ of $X$ is a continuous real-valued function on $\mbb R_+$ with Laplace transform 
\begin{equation}\label{def:scale:fn}
	\mc LW^{(q)}(\theta) = 1/(\psi(\theta)-q), \quad \theta > \Phi(q),\quad q\ge 0,
\end{equation}
where $\psi$ is the Laplace exponent of $X$.
 $W^{(q)}$ is non-negative, strictly increasing and right- and left-differentiable at any $x>0$. Moreover,  $W^{(q)}|_{(0,\infty)}$ is $C^1(0,\infty)$ if $X$ has paths of unbounded variation, which is the case if and only if the Gaussian coefficient $\sigma^2$
is strictly positive or the L\'{e}vy measure $\nu$  satisfies $\int_{(-1,0)}|x|\nu(\td x)=\infty$. Moreover, this is further equivalent to 
$W^{(q)}(0) = 0$. If $X$ has bounded variation paths, $W^{(q)}$ is differentiable at $x>0$ if and only if $\nu(\{-x\})=0$.
Proofs of these facts and background on scale functions can be found in the review article~\cite{KS}.

\section{Proofs of Table \ref{TABLE} for the Infimum problem~\eqref{vsm}}\label{app:Inf}
Recall the parameters $A^\ast$ and $B^\ast$ defined at the start of Section \ref{sec:sol}. By Theorem \ref{thmI}, if $A^\ast \geq B^\ast$ we have that it is optimal to sell immediately. Using that $\psi(\Phi(q)) = q$ we can rewrite $B^\ast$ as
$$
B^\ast = \frac{\sigma^2(\Phi(q)-1) + \mu - J(1)}{\Phi(q)-1} + \frac{ J(\Phi(q)) - J(\Phi(q)-1)}{\Phi(q)-1}.
$$
Hence, the condition $A^\ast \geq B^\ast$ can be expressed as
$$\sigma^2  - \mu + J(-1) + J(1) + q( \ovl R^{-1}-1)   \geq \frac{\sigma^2(\Phi(q)-1) + \mu - J(1) }{\Phi(q)-1}
 + \frac{J(\Phi(q)) - J(\Phi(q)-1)}{\Phi(q)-1},$$
implying 
$ \mu \leq \frac{J(\Phi(q)-1) - J(\Phi(q)) +J(-1)(\Phi(q)-1)}{\Phi(q)}  +J(1) + q(\ovl R^{-1}-1)(1-1/\Phi(q))=m_{\ast\ast}$ (recall
 from Table~\ref{TABLE}).

On the other hand, by Theorem \ref{thmI} we know that if $A^\ast \leq 0$, then is it optimal to hold the stock until default. This condition is expressed as
$\sigma^2 - \mu + J(-1) + J(1) + q( \ovl R^{-1}-1) \leq 0$.
We can now easily deduce that $\mu \geq \sigma^2 + J(-1) + J(1) + q( \ovl R^{-1}-1),$ where the right-hand side equals the quantity $M_{\ast\ast}$ in Table \ref{TABLE}.

\section{Proof of Table \ref{TABLE} for the Supremum Problem~\eqref{vsm2}}\label{app:Sup}
Consider the Supremum problem with $\alpha=0$. According to Theorem \ref{thm:22}, it is optimal to sell immediately when $A_\ast \leq 0 $, where $A_\ast$ has been defined in \eqref{eqn.A_star}. Recalling that $\psi(1)=\mu$, this condition is equivalent to
$\mu \leq q(1-\unl R)$, where the right-hand side term is the quantity $m_\ast$ given in Table \ref{TABLE}.

Regarding the condition to hold the stock until default, from the definition of $M_\ast$ in Table \ref{TABLE} we obtain
$$	\mu \geq \frac{\sigma^2}{2} + \frac{J(\Phi(q)) - J(1)\Phi(q)}{\Phi(q)(\Phi(q)-1)}
   + q(1-\unl R)(1+1/\Phi(q)),
$$
implying 
$\mu  \geq \frac{\frac{\sigma^2}{2} \Phi(q)^2 + (\mu - \frac{\sigma^2}{2} - J(1))\Phi(q) + J(\Phi(q))}{\Phi(q)(\Phi(q)-1)}
+ q(1-\unl R)(1+1/\Phi(q)) - \mu\frac{1}{\Phi(q)-1}.$
Using  $\psi(\Phi(q))=q$, yields $
\mu\Phi(q) \geq \frac{q - \mu \Phi(q)}{(\Phi(q)-1)} + q \Phi(q)(1-\unl R)(1+1/\Phi(q))$. Re-arranging, we get
$
(\mu\Phi(q)^2 - q - q(1-\unl R)(\Phi(q)^2 - 1)/(\Phi(q)-1)\geq 0
$.
After simplifications, we obtain $
(\Phi(q)^2 (\mu - q(1-\unl R)) - \unl R q)/(\Phi(q)-1) \geq 0$.
Equivalently, $\PAR{\frac{\Phi(q)^2 (\mu - q(1-\unl R)) - \unl R q}{(\Phi(q)+1)(q-\mu)\Phi(q)}}  \PAR{\frac{\Phi(q)-1}{q - \mu}}(\Phi(q)+1)\Phi(q) \geq 0$. Hence  $M(q)$ and $m(\alpha,q)$ (with $\alpha=0$) satisfy
\[
\PAR{m(0,q) - M(q)}\PAR{\frac{\Phi(q)-1}{q - \mu}}(\Phi(q)^2+\Phi(q)) \geq 0
\]
Note that $\frac{\Phi(q)-1}{q - \mu} > 0$ as it is proportional to $\E\SBRA{\exp\BRA{X_{T_q} - X^{\ast}_{T_q}}}$, so it follows that $m(0,q) - M(q) \geq 0$ as well, which effectively is the condition to hold the stock until default from Theorem \ref{thm:22}.


\begin{thebibliography}{}

\bibitem[Ano and Ivanov, 2012]{AK}
Ano, K. and Ivanov, R. (2012).
\newblock {On predicting the ultimate maximum for exponential Lévy processes}.
\newblock {\em Electronic Communications in Probability}, 17(none):1 -- 9.

\bibitem[Baurdoux and van Schaik, 2014]{BvS}
Baurdoux, E.~J. and van Schaik, K. (2014).
\newblock Predicting the time at which a l{\'e}vy process attains its ultimate
  supremum.
\newblock {\em Acta Applicandae Mathematicae}, 134(1):21--44.

\bibitem[Bernyk et~al., 2011]{BGP}
Bernyk, V., Dalang, R.~C., and Peskir, G. (2011).
\newblock {Predicting the ultimate supremum of a stable Lévy process with no
  negative jumps}.
\newblock {\em The Annals of Probability}, 39(6):2385 -- 2423.

\bibitem[Bertoin, 1996]{bert96}
Bertoin, J. (1996).
\newblock {\em Cambridge Tracts in Mathematics}.
\newblock Number v. 121 in Cambridge Tracts in Mathematics. Cambridge
  University Press.

\bibitem[Boyarchenko and Levendorskii, 2002]{levboybook2}
Boyarchenko, S.~I. and Levendorskii, S.~Z. (2002).
\newblock {\em Non-Gaussian Merton-Black-Scholes Theory}.
\newblock WORLD SCIENTIFIC.

\bibitem[Carr and Wu, 2003]{CarrWu}
Carr, P. and Wu, L. (2003).
\newblock The finite moment log stable process and option pricing.
\newblock {\em The Journal of Finance}, 58(2):753--777.

\bibitem[Caruana, 2019]{Caruana}
Caruana, M.~A. (2019).
\newblock {Non parametric estimation of the measure associated with the
  Lévy–Khintchine canonical representation}.
\newblock {\em Communications in Statistics - Theory and Methods},
  48(1):100--111.

\bibitem[Carvajal~Pinto and van Schaik, 2021]{CvS}
Carvajal~Pinto, M.~B. and van Schaik, K. (2021).
\newblock {Optimally Stopping at a Given Distance from the Ultimate Supremum of
  a Spectrally Negative Lévy Process}.
\newblock {\em Advances in Applied Probability}, 53(1):279–299.

\bibitem[Cont and Tankov, 2003]{ContTankov}
Cont, R. and Tankov, P. (2003).
\newblock {\em {Financial Modelling with Jump Processes}}.
\newblock Chapman and Hall/CRC Financial Mathematics Series. CRC Press.

\bibitem[du~Toit and Peskir, 2007]{PdT7}
du~Toit, J. and Peskir, G. (2007).
\newblock The trap of complacency in predicting the maximum.
\newblock {\em The Annals of Probability}, 35(1):340--365.

\bibitem[du~Toit and Peskir, 2009]{PdT}
du~Toit, J. and Peskir, G. (2009).
\newblock Selling a stock at the ultimate maximum.
\newblock {\em The Annals of Applied Probability}, 19(3):983--1014.

\bibitem[Espinosa and Touzi, 2012]{ET}
Espinosa, G.-E. and Touzi, N. (2012).
\newblock Detecting the maximum of a scalar diffusion with negative drift.
\newblock {\em SIAM Journal on Control and Optimization}, 50(5):2543--2572.

\bibitem[Gapeev et~al., 2021]{GKL}
Gapeev, P.~V., Kort, P.~M., and Lavrutich, M.~N. (2021).
\newblock Discounted optimal stopping problems for maxima of geometric brownian
  motions with switching payoffs.
\newblock {\em Advances in Applied Probability}, 53(1):pp. 189--219.

\bibitem[Gapeev and Li, 2022]{GL}
Gapeev, P.~V. and Li, L. (2022).
\newblock Optimal stopping problems for maxima and minima in models with
  asymmetric information.
\newblock {\em Stochastics}, 94(4):602--628.

\bibitem[Gapeev and Rodosthenous, 2016]{GR}
Gapeev, P.~V. and Rodosthenous, N. (2016).
\newblock {Perpetual American options in diffusion-type models with running
  maxima and drawdowns}.
\newblock {\em Stochastic Processes and their Applications}, 126(7):2038--2061.

\bibitem[Gegler and Stadtmüller, 2010]{GS2010}
Gegler, A. and Stadtmüller, U. (2010).
\newblock {Estimation of the characteristics of a Lévy process}.
\newblock {\em Journal of Statistical Planning and Inference},
  140(6):1481--1496.

\bibitem[Graversen et~al., 2001]{GPS}
Graversen, S.~E., Peskir, G., and Shiryaev, A.~N. (2001).
\newblock {Stopping Brownian Motion Without Anticipation as Close as Possible
  to Its Ultimate Maximum}.
\newblock {\em Theory of Probability \& Its Applications}, 45(1):41--50.

\bibitem[Kuznetsov et~al., 2012]{KS}
Kuznetsov, A., Kyprianou, A.~E., and Rivero, V. (2012).
\newblock {\em The theory of scale functions for spectrally negative {L}\'evy
  processes}.
\newblock {L}\'evy Matters - Springer Lecture Notes in Mathematics.

\bibitem[Madan and Schoutens, ]{MS}
Madan, D.~B. and Schoutens, W.
\newblock Break on through to the single side.
\newblock {\em Journal of Credit Risk}, 4(3):3--20.

\bibitem[Mijatovi\'{c} et~al., 2026]{YouTube_talk}
Mijatovi\'{c}, A., Pistorius, M.~R., and Mata, D. (2026).
\newblock {Y}ou{T}ube video on ``optimal time to sell a stock in the presence
  of gap, default and volatility risks''.
\newblock \href{https://youtu.be/SPCRrN8Xawo}{\underline{Presentation}} on the
  YouTube channel
  \href{https://www.youtube.com/@prob-am7844}{\underline{Prob-AM}}.

\bibitem[Mijatović et~al., 2015]{MVJ}
Mijatović, A., Vidmar, M., and Jacka, S. (2015).
\newblock Markov chain approximations to scale functions of lévy processes.
\newblock {\em Stochastic Processes and their Applications},
  125(10):3932--3957.

\bibitem[Peskir and Shiryaev, 2006]{PesShir}
Peskir, G. and Shiryaev, A. (2006).
\newblock {\em Optimal Stopping and Free-Boundary Problems}.
\newblock Lectures in Mathematics. ETH Z{\"u}rich. Birkh{\"a}user Basel.

\bibitem[Rodosthenous and Zhang, 2020]{RZ}
Rodosthenous, N. and Zhang, H. (2020).
\newblock When to sell an asset amid anxiety about drawdowns.
\newblock {\em Mathematical Finance}, 30(4):1422--1460.

\bibitem[Sato, 1999]{Sato}
Sato, K.-I. (1999).
\newblock {\em {L{\'e}vy Processes and Infinitely Divisible Distributions}}.
\newblock Cambridge studies in advanced mathematics. Cambridge University
  Press.

\bibitem[Shiryaev et~al., 2008]{SXZ}
Shiryaev, A., Xu, Z., and Zhou, X.~Y. (2008).
\newblock Thou shalt buy and hold.
\newblock {\em Quantitative Finance}, 8(8):765--776.

\bibitem[Widder, 1941]{Widder1941Laplace}
Widder, D.~V. (1941).
\newblock {\em The Laplace Transform}.
\newblock Princeton University Press, Princeton, NJ.

\bibitem[Zervos et~al., 2013]{zervos}
Zervos, M., Johnson, T.~C., and Alazemi, F. (2013).
\newblock Buy-low and sell-high investment strategies.
\newblock {\em Mathematical Finance}, 23(3):560--578.

\bibitem[Zhang, 2001]{Zhang}
Zhang, Q. (2001).
\newblock {Stock Trading: An Optimal Selling Rule}.
\newblock {\em SIAM Journal on Control and Optimization}, 40(1):64--87.

\end{thebibliography}
\end{document}